\documentclass[conference]{IEEEtran}
\IEEEoverridecommandlockouts
\usepackage{cite}
\usepackage{amsmath,amssymb,amsfonts}
\usepackage{algorithmic}
\usepackage{graphicx}
\usepackage{textcomp}
\usepackage{xcolor}
\usepackage{booktabs}
\usepackage{array}
\usepackage{url}
\usepackage{xurl}
\urldef{\urlNanking}\url{https://commons.wikimedia.org/wiki/File:Pr%C3%BCfungszellen-Nanking.jpg}
\newtheorem{theorem}{Theorem}
\newcommand{\Hinf}{$\mathcal{H}_\infty$}
\newcommand{\ub}{\bar u}
\newcommand{\lb}{\bar\ell}
\newcommand{\qlo}{\underline q}
\newcommand{\qhi}{\overline q}
\newcommand{\vlo}{\underline v}
\newcommand{\vhi}{\overline v}
\makeatletter
\newcommand{\val}[1]{\@ifundefined{val@#1}{\textbf{[MISSING:\detokenize{#1}]}}{\csname val@#1\endcsname}}
\expandafter\def\csname val@ab\endcsname{429}
\expandafter\def\csname val@as\endcsname{2000}
\expandafter\def\csname val@dv\endcsname{4.0}
\expandafter\def\csname val@dh\endcsname{0.257}
\expandafter\def\csname val@psiV\endcsname{0.507}
\expandafter\def\csname val@n_rivals\endcsname{13}
\expandafter\def\csname val@n_per_cond\endcsname{150}
\expandafter\def\csname val@r_vote\endcsname{0.49}
\expandafter\def\csname val@ci_vote\endcsname{0.47--0.51}
\expandafter\def\csname val@c_republic_appeal\endcsname{1.20 (1.17--1.22)}
\expandafter\def\csname val@c_switch_matched\endcsname{0.94 (0.91--0.97)}
\expandafter\def\csname val@f_vote\endcsname{0.49 (0.47--0.51)}
\expandafter\def\csname val@f_republic\endcsname{0.66 (0.65--0.68)}
\expandafter\def\csname val@f_context\endcsname{0.62 (0.60--0.65)}
\expandafter\def\csname val@rms_student_vote\endcsname{1.46}
\expandafter\def\csname val@rms_student_appeal\endcsname{0.93}
\expandafter\def\csname val@n_rivals_beaten\endcsname{9}
\expandafter\def\csname val@ph_vote_ncell\endcsname{36}
\expandafter\def\csname val@ph_switch_matched_min\endcsname{0.47}
\expandafter\def\csname val@ph_switch_matched_max\endcsname{2.14}
\expandafter\def\csname val@pair_A_fav\endcsname{27}
\expandafter\def\csname val@pair_B_fav\endcsname{3}
\expandafter\def\csname val@env_backup_min\endcsname{10}
\expandafter\def\csname val@env_backup_max\endcsname{50}
\expandafter\def\csname val@w_hinf_share\endcsname{57--72}
\expandafter\def\csname val@sens_appeal_vs_solo_nobc\endcsname{0.98 (0.95--1.02)}
\expandafter\def\csname val@sens_republic_appeal_vs_solo_nobc\endcsname{0.81 (0.79--0.83)}
\expandafter\def\csname val@r_vote_runnerup\endcsname{0.88}
\expandafter\def\csname val@r_vote_random\endcsname{0.76}
\expandafter\def\csname val@fold_minimax_inv\endcsname{13}
\expandafter\def\csname val@c2_R1_servo_seat_standalone\endcsname{0.81 (0.79--0.83)}
\expandafter\def\csname val@c2_unsound_servo_vout\endcsname{19.0}
\expandafter\def\csname val@c2_R2_servo_vin_standalone\endcsname{1.76 (1.69--1.84)}
\expandafter\def\csname val@c2_R1_flex_seat_standalone\endcsname{0.39 (0.37--0.41)}
\expandafter\def\csname val@c2_R1_flex_vout_standalone\endcsname{4.28 (4.04--4.51)}
\expandafter\def\csname val@c2_R2_flex_vout_standalone\endcsname{0.72 (0.69--0.74)}
\expandafter\def\csname val@c2_R2_flex_vout_residual\endcsname{0.82 (0.76--0.87)}
\expandafter\def\csname val@c2_R2_flex_vout_fixed\endcsname{0.76 (0.73--0.80)}
\expandafter\def\csname val@c2_unsound_flex_vout\endcsname{19.4}
\expandafter\def\csname val@c2_R2_flex_vin_standalone\endcsname{1.20 (1.13--1.27)}
\expandafter\def\csname val@c2_pool_R2_all_faulted_residual\endcsname{1.09 (1.07--1.11)}
\expandafter\def\csname val@c2_n_cell\endcsname{400}
\expandafter\def\csname val@c2_flex_Jm\endcsname{1.5--2.0}
\expandafter\def\csname val@c2_flex_Jl\endcsname{0.3--0.7}
\expandafter\def\csname val@c2_flex_fa\endcsname{15--80}
\expandafter\def\csname val@c2_flex_zeta\endcsname{0.02--0.06}
\expandafter\def\csname val@c2_flex_rviol_R2\endcsname{1.68}
\expandafter\def\csname val@c2_primr_g1_standalone\endcsname{0.86}
\expandafter\def\csname val@c2_primr_g2_standalone\endcsname{1.15}
\expandafter\def\csname val@c2_self_n_R2worse\endcsname{8}
\expandafter\def\csname val@c2_self_R1_servo_seat_4\endcsname{1.11 (1.07--1.14)}
\expandafter\def\csname val@c2_self_R1_flex_seat_4\endcsname{1.10 (1.05--1.15)}
\expandafter\def\csname val@c2_load_min\endcsname{15}
\expandafter\def\csname val@c2_load_max\endcsname{17}
\expandafter\def\csname val@g1_pct_servo_none\endcsname{6}
\expandafter\def\csname val@g1_r_fixed_servo_none\endcsname{1.01}
\expandafter\def\csname val@g1_gate_servo_seat\endcsname{0.95 (0.92--0.98)}
\expandafter\def\csname val@g1_r_fixed_flex_vout\endcsname{0.89}
\expandafter\def\csname val@g1_pool_vs_best\endcsname{0.87 (0.87--0.88)}
\expandafter\def\csname val@g1_pct_pool_vs_best\endcsname{13}
\expandafter\def\csname val@g1_pct_pool_vs_best_all10\endcsname{10}
\expandafter\def\csname val@g1_pool_residual_r\endcsname{0.77 (0.76--0.77)}
\expandafter\def\csname val@g1_pool_R2\endcsname{0.58 (0.57--0.59)}
\expandafter\def\csname val@g1_pool_fixed\endcsname{0.96 (0.95--0.96)}
\expandafter\def\csname val@g1_pct_pool_fixed\endcsname{4}
\expandafter\def\csname val@g1_pool_noscreen\endcsname{0.81 (0.80--0.82)}
\expandafter\def\csname val@g1_pct_pool_noscreen\endcsname{19}
\expandafter\def\csname val@g1_pool_noaudit\endcsname{0.77 (0.76--0.78)}
\expandafter\def\csname val@g1_pct_pool_noaudit\endcsname{23}
\expandafter\def\csname val@g1_pool_w0\endcsname{0.99 (0.99--1.00)}
\expandafter\def\csname val@g1_pool_single_sar4\endcsname{0.86 (0.85--0.87)}
\expandafter\def\csname val@g1_pct_pool_single_sar4\endcsname{14}
\expandafter\def\csname val@g1_single_range\endcsname{0.17--0.86}
\expandafter\def\csname val@g1_n_pass\endcsname{6}
\expandafter\def\csname val@g1_n_better\endcsname{6}
\expandafter\def\csname val@g1_n_worse\endcsname{2}
\expandafter\def\csname val@g1_kappa\endcsname{1.40}
\expandafter\def\csname val@g1_agree_lo\endcsname{0.95}
\expandafter\def\csname val@g1_agree_hi\endcsname{0.23}
\expandafter\def\csname val@g1_n_appeals\endcsname{302{,}568}
\expandafter\def\csname val@g1_n_cell\endcsname{400}
\expandafter\def\csname val@g1_flex_gain\endcsname{24--26}
\expandafter\def\csname val@g1_servo_gain\endcsname{5--11}
\expandafter\def\csname val@m_flip_x0\endcsname{2}
\expandafter\def\csname val@m_flip_x1\endcsname{7}
\expandafter\def\csname val@m_flip_x2\endcsname{32}
\expandafter\def\csname val@m_flip_x3\endcsname{25}
\expandafter\def\csname val@m_flip_x4\endcsname{62}
\expandafter\def\csname val@m_flip_x6\endcsname{84}
\expandafter\def\csname val@m_flip_x7\endcsname{61}
\expandafter\def\csname val@m_share_xlt1\endcsname{1.1}
\expandafter\def\csname val@m_flip_all\endcsname{77}
\expandafter\def\csname val@m_flip_pred\endcsname{99.8}
\expandafter\def\csname val@m_flip_notpred\endcsname{75}
\expandafter\def\csname val@m_accuracy\endcsname{32}
\expandafter\def\csname val@p_switch_matched\endcsname{0.52}
\expandafter\def\csname val@p_republic_appeal\endcsname{0.41}
\expandafter\def\csname val@v_sar4_fault\endcsname{1.16}
\expandafter\def\csname val@v_sar4_peace\endcsname{0.97}
\expandafter\def\csname val@v_R3_noscreen_fault\endcsname{1.23}
\expandafter\def\csname val@v_sar2_fault\endcsname{1.58}
\expandafter\def\csname val@v_sar2_peace\endcsname{1.20}
\expandafter\def\csname val@v_R2_fault\endcsname{1.73}
\expandafter\def\csname val@v_sar1_fault\endcsname{2.95}
\expandafter\def\csname val@v_sar1_peace\endcsname{3.48}
\expandafter\def\csname val@fb_fault_range\endcsname{2.9--3.7}
\expandafter\def\csname val@fb_nofault_max\endcsname{0.04}
\expandafter\def\csname val@fb_during_fault_share\endcsname{86--92}
\expandafter\def\csname val@fault4_share\endcsname{3.2--3.6}
\expandafter\def\csname val@w0_n_pass\endcsname{4}
\expandafter\def\csname val@w0_flex_gain\endcsname{23--25}
\expandafter\def\csname val@t_R3_med\endcsname{1.8}
\expandafter\def\csname val@t_R3_p99\endcsname{3.3}
\expandafter\def\csname val@t_fixed_med\endcsname{1.8}
\expandafter\def\csname val@t_fixed_p99\endcsname{2.6}
\expandafter\def\csname val@t_noaudit_med\endcsname{1.5}
\expandafter\def\csname val@t_noaudit_p99\endcsname{3.4}
\expandafter\def\csname val@t_residual_med\endcsname{1.3}
\expandafter\def\csname val@t_residual_p99\endcsname{2.6}
\expandafter\def\csname val@t_mpc_med\endcsname{462}
\expandafter\def\csname val@t_mpc_p99\endcsname{1007}
\expandafter\def\csname val@t_seat_med\endcsname{7--20}
\expandafter\def\csname val@t_seat_p99\endcsname{18--47}
\expandafter\def\csname val@t_repair_med\endcsname{25}
\expandafter\def\csname val@t_repair_p99\endcsname{72}
\expandafter\def\csname val@t_est_med\endcsname{236}
\expandafter\def\csname val@t_est_p99\endcsname{374}
\expandafter\def\csname val@t_adm_med\endcsname{35}
\expandafter\def\csname val@t_adm_p99\endcsname{121}
\expandafter\def\csname val@t_backup_med\endcsname{15}
\expandafter\def\csname val@t_backup_p99\endcsname{40}
\expandafter\def\csname val@t_elect_med\endcsname{43}
\expandafter\def\csname val@t_elect_p99\endcsname{82}
\expandafter\def\csname val@t_audit2_med\endcsname{80}
\expandafter\def\csname val@t_audit2_p99\endcsname{209}
\expandafter\def\csname val@t_audit5_med\endcsname{84}
\expandafter\def\csname val@t_audit5_p99\endcsname{227}
\expandafter\def\csname val@rep_err_servo\endcsname{0.007}
\expandafter\def\csname val@rep_err_flex\endcsname{0.009}
\expandafter\def\csname val@rep_err_bound_flex\endcsname{0.04}
\expandafter\def\csname val@ec_n_samples\endcsname{8,000,000}
\expandafter\def\csname val@ec_susp_total\endcsname{2,512}
\expandafter\def\csname val@ec_susp_max\endcsname{0.07}
\expandafter\def\csname val@ec_box_vout\endcsname{4.7--5.8}
\expandafter\def\csname val@ec_box_qstep\endcsname{0.2}
\makeatother

\begin{document}

\title{Politics in Control Design: Elections, Courts, and a Bill of Rights for Redundant Feedback Loops
\thanks{This work was supported by the Korean Ministry of Trade, Industry and Energy (MOTIE) under Grant RS-2024-00442168, through the Mechanical Equipment Industry Technology Development Program administered by KEIT. Corresponding authors: Soyi Jung, Soohyun Park, and Joongheon Kim.}
}

\author{\IEEEauthorblockN{Mehdi Heydari Shahna}
\IEEEauthorblockA{\textit{Faculty of Engineering and Natural Sciences} \\
\textit{Tampere University}\\
Tampere, Finland \\
mehdi.heydarishahna@tuni.fi}
\and
\IEEEauthorblockN{Soyi Jung}
\IEEEauthorblockA{\textit{Department of Electrical and Computer Engineering} \\
\textit{Ajou University}\\
Suwon, Republic of Korea \\
sjung@ajou.ac.kr}
\and
\IEEEauthorblockN{Soohyun Park}
\IEEEauthorblockA{\textit{Division of Software} \\
\textit{Sookmyung Women's University}\\
Seoul, Republic of Korea \\
soohyun.park@sookmyung.ac.kr}
\and
\IEEEauthorblockN{Joongheon Kim}
\IEEEauthorblockA{\textit{School of Electrical Engineering} \\
\textit{Korea University}\\
Seoul, Republic of Korea \\
joongheon@korea.ac.kr}
\and
\IEEEauthorblockN{Jouni Mattila}
\IEEEauthorblockA{\textit{Faculty of Engineering and Natural Sciences} \\
\textit{Tampere University}\\
Tampere, Finland \\
jouni.mattila@tuni.fi}
}

\maketitle

\begin{abstract}
Redundant controllers supply several candidate commands at every sample, and an arbitration rule decides which one is applied. This paper treats the rule as a form of government. An autocracy lets one controller command, a direct democracy takes a vote, a meritocracy weights the votes, and a constitutional form adds two institutions: a court, to which one losing command can appeal on a model of the plant, and a bill of rights, a certified admission check that keeps every ruler within the position and velocity limits. Three simulation studies with analysis plans fixed in advance compare these forms on a servo axis and a flexible drive with five controllers of different design. A court halves the tracking error of a direct democracy when its evidence is sound, and it becomes the largest source of error when a sensor fault corrupts the measurements that it shares with the controllers. A constitution with rules of evidence, which repair the velocity measurement, and with disqualification of faulty controllers is then compared with the best standalone controller of each of ten test conditions, selected in hindsight. The prespecified criterion, at least 5\% less error in each of the eight conditions with faults and at most 5\% more in the two without, both with 95\% confidence, is not met: it holds in five of the eight and in one of the two. Pooled over the conditions with faults, the constitution has 13\% less error than that controller; the gain is 24--26\% on the flexible drive and 5--11\% on the rigid servo under controller-output or velocity-sensor faults, and the loss is 5--6\% on the rigid servo without faults or with an encoder offset. Replacing the election by a fixed incumbent with voting fallback under the same court costs 4\%. The paper states which form of government is better under which conditions and when a single disturbance-observer controller is the simpler answer.
\end{abstract}


\section{Introduction}\label{sec:intro}
\begin{figure*}[!t]
\centerline{\includegraphics[width=\textwidth]{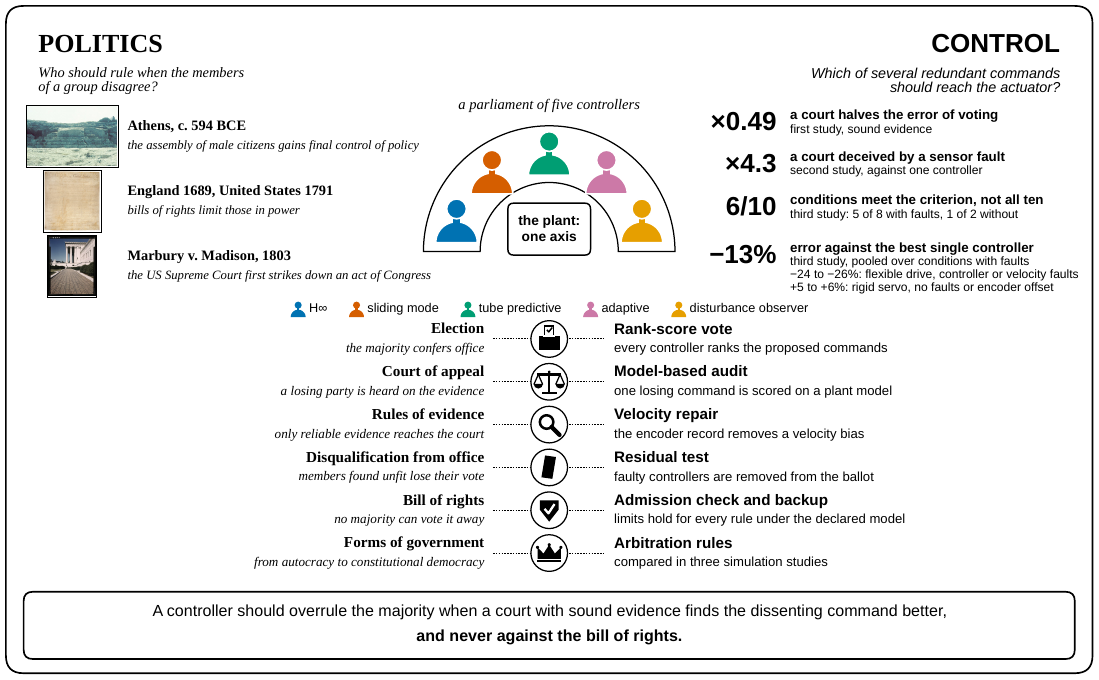}}
\caption{Politics and control in this paper. Who should rule when the members of a group disagree is a question of politics, and which of several redundant commands should reach the actuator is the same question for a feedback loop. Each political institution on the left has a counterpart in the loop on the right, and the top right gives the headline result of each of the three simulation studies. The prespecified criterion of the third study, at least 5\% less error than the best standalone controller in each of the eight conditions with faults and at most 5\% more in each of the two without, each with 95\% confidence, is not met: it holds in five of the eight and in one of the two (Table~\ref{tab:gate}). Pooled over the conditions with faults, the error is 13\% lower than that of this controller; the gain is 24--26\% on the flexible drive under controller-output or velocity-sensor faults, and the loss is 5--6\% on the rigid servo without faults or with an encoder offset. The limits of the bill of rights are guaranteed by Theorem~\ref{thm:safety} under the declared model of the plant and the sensors; outside that model they are observed to hold but are not proved. The parliament is drawn with anonymous figures. The photographs at the top left show the Pnyx in Athens, the US Bill of Rights, and the US Supreme Court and illustrate the milestones only (J.~Lendering/Livius.org, CC0; National Archives; Library of Congress; see Appendix~\ref{app:credits}); sources for the milestones are in Appendix~\ref{app:dict}.\label{fig:poster}}
\end{figure*}

Redundancy is the oldest answer to the question of what a control system should do when one of its parts is wrong. Flight computers are replicated and their outputs compared \cite{yeh1996}, safety-critical software is written in several versions \cite{avizienis1985}, and an experimental controller is commonly wrapped in a simpler, verified one that takes over when a monitored envelope is approached \cite{seto1998,sha2001}. In each case, several candidate commands are available at every sample, and a rule must decide which one reaches the actuator. Who should rule when the members of a group disagree is also the oldest question of politics, and this paper borrows its answers. Fig.~\ref{fig:poster} sets out the correspondence between the two questions on which the paper is built.

\begin{figure*}
\centerline{\includegraphics[width=0.9\textwidth]{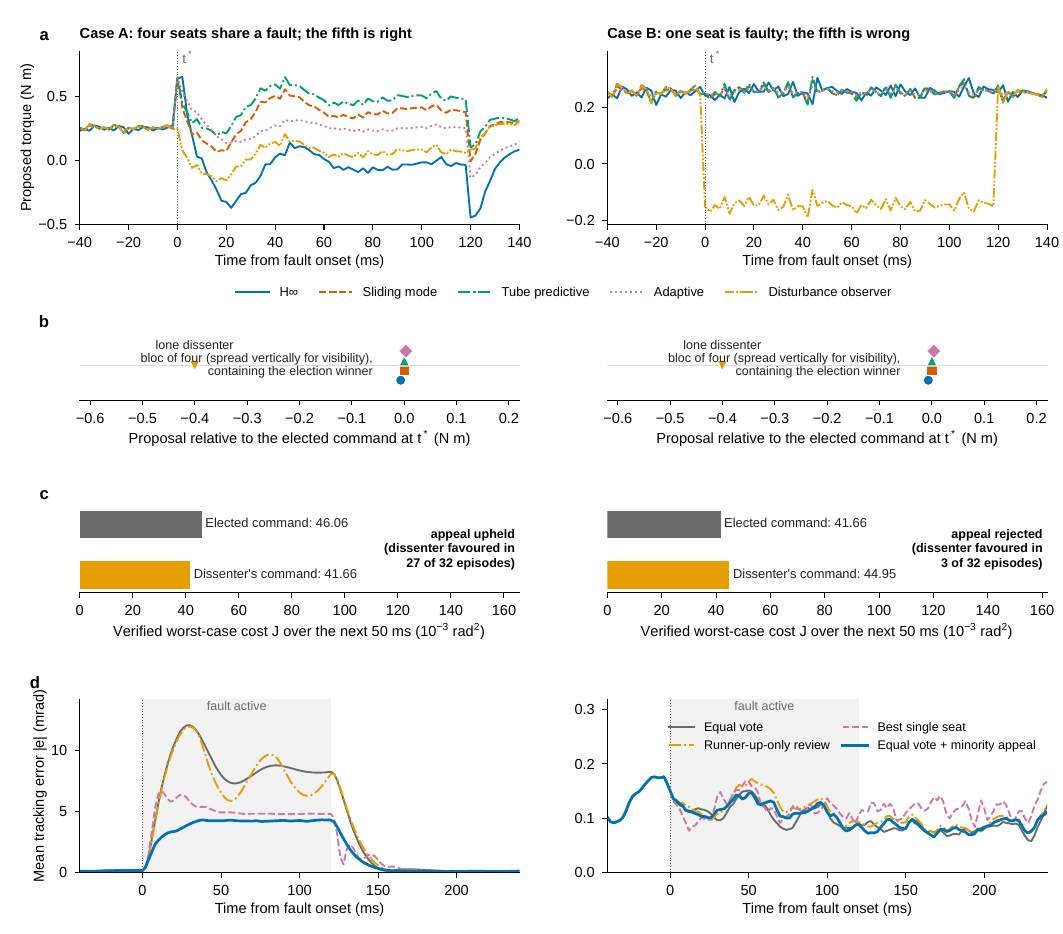}}
\caption{Two ballots that look the same and call for different commands. Thirty-two episodes are run to the same instant under an equal vote; then a bias of $+0.4$~N$\,$m is added to four of the five controllers (case A) or a bias of $-0.4$~N$\,$m to the fifth controller (case B) for 120~ms, and every rule is continued from the same state. (a) The five proposals in one episode. The five controllers are an $\mathcal{H}_\infty$ design, a sliding-mode design, a tube model predictive design, an adaptive design, and a disturbance-observer design. (b) The ballot at the instant of the fault, relative to the elected command. The two cases coincide, so that no rule that reads only the ballot, the proposals relative to one another, can distinguish them; the absolute proposals differ by the bias of 0.4~N$\,$m. (c) The audited worst-case cost of the elected and of the dissenting command in that episode, and the number of episodes in which the audit favors the dissenter. (d) Mean absolute tracking error over the 32 episodes under four rules. The vertical scales of the two cases differ by a factor of about 40.\label{fig:pair}}
\end{figure*}

The difficulty that such a rule faces is captured by the two cases of Fig.~\ref{fig:pair}. Five controllers of different design propose a torque for the same servo axis at every sample, and the proposal that wins a vote among them is applied. In case A, a common fault biases four of the five proposals, and the fifth controller is the only one that is right. In case B, a fault biases the fifth controller alone, and it is the only one that is wrong. Relative to the elected command, the two ballots are the same: four proposals agree, and one dissents by the same amount. A rule that reads only the ballot, that is, the proposals relative to one another, cannot treat the two cases differently, and a majority vote is wrong in case A by construction. The example shows no more than that. The absolute proposals differ by the bias: in case A the four agreeing proposals have moved by 0.4~N$\,$m from the command applied one sample earlier, and in case B the dissenting proposal has. A rule that compares the proposals with the previous command or with a model-based reference command could therefore tell the two cases apart in this example, at the price of judging the proposals against something outside the ballot, which is what the residual supervisor of the later studies does with a reference command and what the audit does with a model of the plant.

What tells the two cases apart is what the plant does next. A rule that predicts the tracking cost of both commands on a model of the plant, called an audit in this paper, favors the dissenter in \val{pair_A_fav} of 32 episodes of case A and in \val{pair_B_fav} of 32 episodes of case B. The audit reduces the error during the fault in case A substantially and leaves case B almost unchanged (Fig.~\ref{fig:pair}(d)). A controller should therefore overrule the majority when a model-based audit finds the dissenting command better. The remainder of the paper shows that this answer is incomplete in two respects. The audit is only as good as the measurements on which it predicts, and the authority to overrule must never extend to the position and velocity limits of the plant.

\begin{figure*}
\begin{minipage}[t]{0.32\textwidth}
{\sffamily\bfseries\fontsize{9}{10}\selectfont a}\par\smallskip
\includegraphics[width=\linewidth]{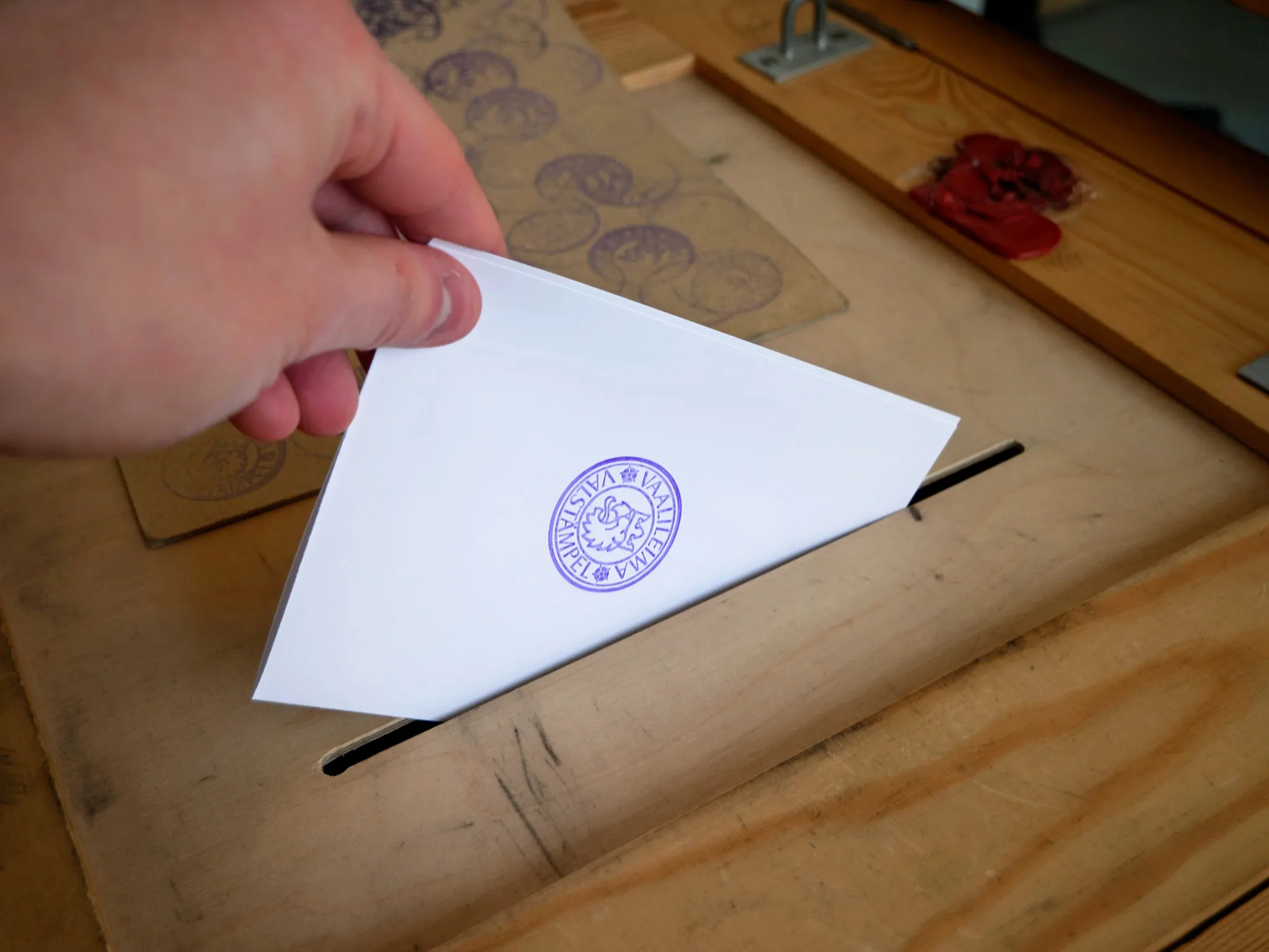}\par\smallskip
{\sffamily\fontsize{6.5}{8}\selectfont\urlstyle{same}Photo: Santeri Viinam\"aki, CC BY-SA~4.0,\\\url{https://creativecommons.org/licenses/by-sa/4.0/}\par}
\end{minipage}\hfill
\begin{minipage}[t]{0.66\textwidth}
{\sffamily\bfseries\fontsize{9}{10}\selectfont b}\par\smallskip
\includegraphics[width=\linewidth]{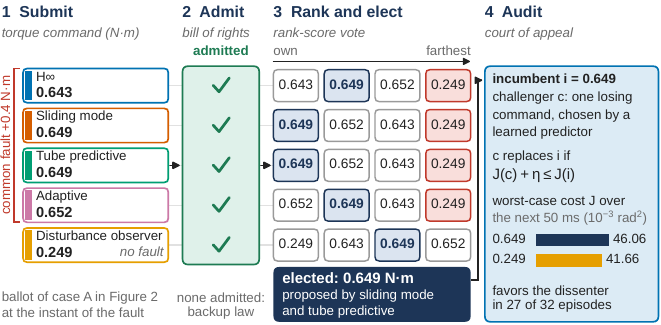}
\end{minipage}
\caption[From the polling station to one sample of the loop]{From the polling station to one sample of the loop. (a) A voter casts a ballot in Finland's parliamentary election on 14 April 2019. The photograph illustrates the voting analogy only. It is not part of the study, and it does not imply that any voter endorses a controller. Photo: Santeri Viinam\"aki, ``Election voting 20190414,'' Wikimedia Commons, \url{https://commons.wikimedia.org/wiki/File:Election_voting_20190414.jpg}. Reproduced without modification under the Creative Commons Attribution-ShareAlike 4.0 International license (CC BY-SA 4.0, \url{https://creativecommons.org/licenses/by-sa/4.0/}), which grants permission for this use. (b) The corresponding steps in one sample of the loop, for the ballot of case A of Fig.~\ref{fig:pair} at the instant of the fault, in the episode drawn there. (1) The five controllers submit their torque commands. The commands of the $\mathcal{H}_\infty$, sliding-mode, tube predictive, and adaptive designs carry the common bias of $+0.4$~N$\,$m, and that of the disturbance-observer design does not. (2) The admission check of Theorem~\ref{thm:safety}, the bill of rights, admits all five commands. If it admitted none, the backup law would be applied. (3) Each seat ranks the admitted commands by their distance from its own, and the rank-score vote (Appendix~\ref{app:voting}) elects 0.649~N$\,$m, the command proposed by both the sliding-mode and the tube predictive design. The dissenting command of 0.249~N$\,$m is uniquely the farthest for every other seat and, under the equal weights of this election, is not elected (Property~2 in Appendix~\ref{app:voting}). (4) The audit enters after the election. The elected command becomes the incumbent, a learned predictor picks one losing command as the challenger, and the challenger replaces the incumbent if \eqref{eq:appeal} holds. The worst-case costs \eqref{eq:J} shown are those of Fig.~\ref{fig:pair}(c): the dissenting command has the lower cost, so that the audit favors the dissenter, as it does in \val{pair_A_fav} of the 32 episodes.\label{fig:polling}}
\end{figure*}

\begin{figure*}
\centerline{\includegraphics[width=\textwidth]{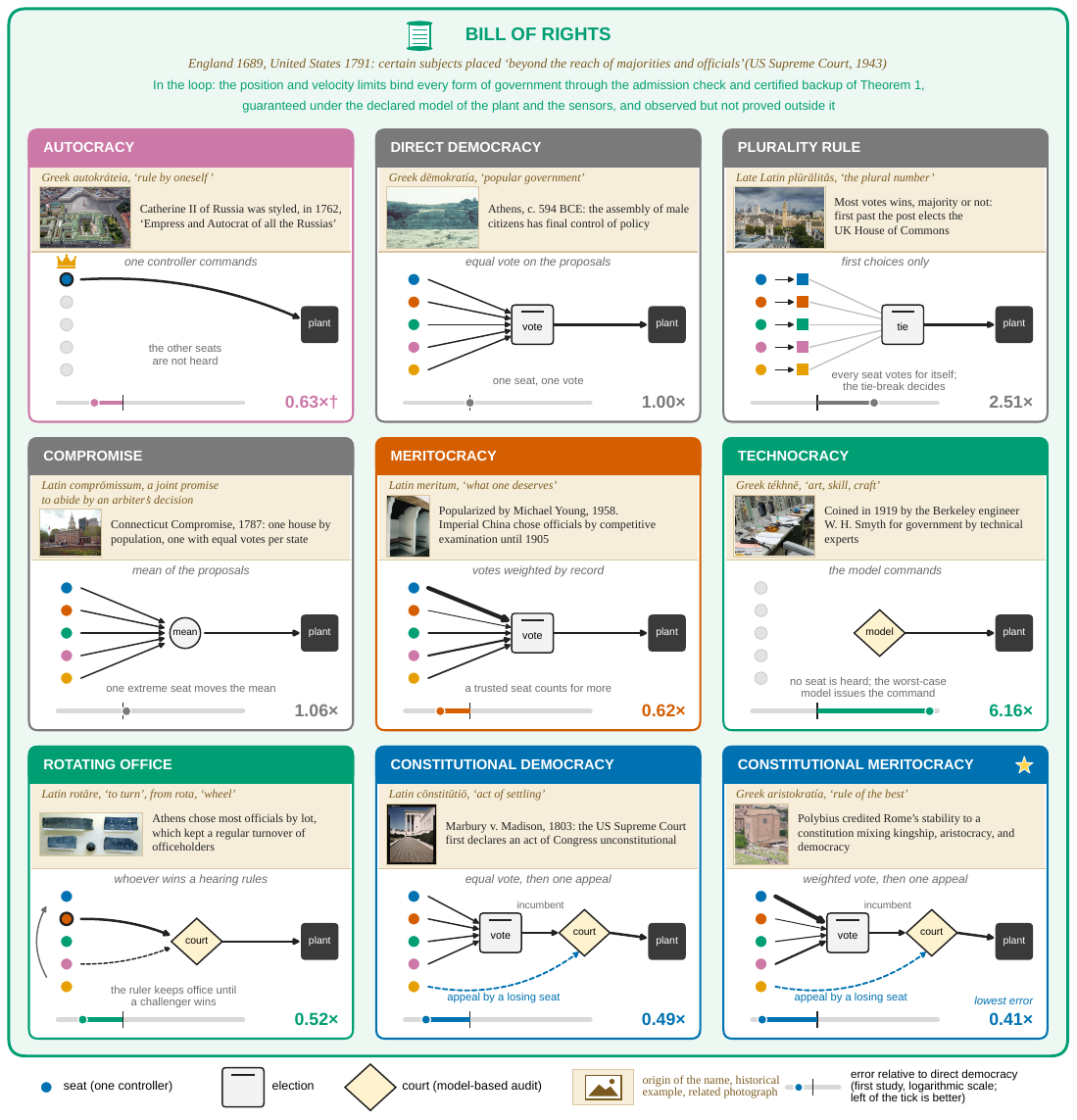}}
\caption{Nine forms of government for a feedback loop with five controllers. The tinted band of each card gives the origin of the name and one historical example, with sources in Appendix~\ref{app:dict}, beside a photograph of a related place or object. Below the band, each card shows how the proposals of the five seats (colored circles) become the command applied to the plant, and the tracking error of that form in the first study relative to the direct democracy, as a ratio of geometric means over the test episodes with learned seats. The three forms in the bottom row have a court, a model-based audit that hears one challenger at every sample. The green frame is the bill of rights of Theorem~\ref{thm:safety}, which binds every form under the declared model of the plant and the sensors; outside that model, as under a sensor fault beyond the declared bound or on the two-mass drive of the later studies, the limits are observed to hold but are not guaranteed. The star marks the lowest error. The dagger marks a value biased against the autocrat by the common interface of the first study; the fair comparison is made in the third study. The photographs illustrate the analogy only; on the technocracy card, the restored Apollo mission control room stands for control by experts in general. Photos, by card: A.~Shiva/Wikipedia, CC BY-SA~4.0; J.~Lendering/Livius.org, CC0; User:Colin/Wikimedia Commons, CC BY-SA~4.0; Rdsmith4/Wikimedia Commons, CC BY-SA~2.5; Dr.~Meierhofer/Wikimedia Commons, CC BY-SA~3.0; NASA/R.~Markowitz; J.~Lendering/Livius.org, CC0; Library of Congress, FSA/OWI Collection; J.~Lendering/Livius.org, CC0. All are shown in full and only scaled; subjects, sources, and licenses are listed in Appendix~\ref{app:credits}.\label{fig:regimes}}
\end{figure*}

Political institutions have faced the same difficulty for as long as groups have had to act as one, and Fig.~\ref{fig:poster} pairs each institution with its counterpart in the feedback loop studied here. The members of parliament are five controllers of different design that govern one axis. The election is a vote among their proposed commands, the court is a model-based audit of one losing command, the rules of evidence are a repair of the velocity measurement, disqualification from office is a residual test that removes faulty controllers, and the bill of rights is a certified admission check that no vote and no verdict can override, with a guarantee that holds under the declared model of the plant and its sensors. Fig.~\ref{fig:polling} sets a photograph of a ballot being cast beside one sample of the loop and follows the ballot of case A through submission, admission, election, and audit. Appendix~\ref{app:groups} shows, with photographs, six ways in which groups reach one decision, from a show of hands to weighted votes, and the counterpart of each in the loop. The banner at the bottom of Fig.~\ref{fig:poster} gives the answer of the paper to the question of when a controller should overrule the majority. Each form of government also has a counterpart among the arbitration rules of control engineering. Fig.~\ref{fig:regimes} draws nine of them for a loop with five controllers, together with the tracking error that each achieves in the first study. The paper asks which form of government governs a feedback loop best, and under which conditions.

The political vocabulary is an analogy that names design choices compactly, and Appendix~\ref{app:dict} translates every term. The vocabulary adds no mechanism. In control terms, the constitutional forms are performance-based supervisory switching \cite{hespanha2003,safonov1997} inside a safety filter \cite{ames2017,wabersich2021}, with the command of the majority as the default. The rankings reported here concern arbitration rules for controllers, and they imply nothing about the government of human societies.

The paper makes four contributions, each supported by the results named with it.
\begin{itemize}
\item \textit{A bill of rights: a safety guarantee that does not depend on the form of government.} An admission check and a backup law, both stated in closed form, keep position and velocity within their limits for every state consistent with the measurements, at and between samples, whichever rule selects among the admitted commands, provided that the plant and the sensors satisfy the declared model: rigid-axis dynamics with bounded inertia, load, load rate, and measurement errors (Theorem~\ref{thm:safety}, Figs.~\ref{fig:arch} and~\ref{fig:env}, and Appendix~\ref{app:proof}). On the two-mass drive and under sensor faults beyond the declared bound, the premises fail, and the limits are observed but not guaranteed.
\item \textit{Evidence that a court halves the error of a direct democracy when the measurements are sound.} In the first study the audit reduces the tracking error of an equal vote to \val{r_vote} of its value, each of the three forms with a court in Fig.~\ref{fig:regimes} has lower error than each of the six forms without one, and most of the benefit comes from challengers far from the consensus (Figs.~\ref{fig:regimes}, \ref{fig:first}, and~\ref{fig:phase}).
\item \textit{A demonstration that the court fails when a fault reaches its evidence, and a rule of evidence that repairs it.} A velocity-sensor fault shared by all controllers raises the error of the audited vote to about four times that of a standalone controller. A kinematic consistency relation between the two sensors detects the fault and, in a second step, identifies and removes the sensor bias (Figs.~\ref{fig:second} and~\ref{fig:repair}).
\item \textit{A prespecified test of the complete constitution against the strongest autocrat, and a verdict on which form of government is better.} The criterion, at least 5\% less error in each of the eight conditions with faults and at most 5\% more in each of the two without, each with 95\% confidence, is not met: it holds in five of the eight conditions with faults and in one of the two without. Pooled over the eight conditions with faults, the constitution has \val{g1_pct_pool_vs_best}\% less error than the standalone controller selected in hindsight, with gains of \val{g1_flex_gain}\% on the flexible drive under controller-output or velocity-sensor faults and losses of 5--6\% on the rigid servo without faults or with an encoder offset, and it has \val{g1_pct_pool_fixed}\% less error than a fixed incumbent with voting fallback under the same audit (Table~\ref{tab:gate} and Figs.~\ref{fig:gate}, \ref{fig:third}, and~\ref{fig:verdict}). An exact condition for a quadratic cost and \val{g1_n_appeals} recorded verdicts show when a sensor fault reverses a verdict of the audit (Fig.~\ref{fig:trust}).
\end{itemize}
Three simulation studies support the second to fourth contributions. All results are obtained in simulation of single-axis plants. No hardware experiment is reported. The statements that are proved are Theorem~\ref{thm:safety} and two properties of the election. Every other statement is an observation on the benchmark.

\section{Forms of Government for a Feedback Loop}
Each form of government in Fig.~\ref{fig:regimes} corresponds to an engineering tradition, and each tradition has a known weakness.

\textit{Autocracy.} One controller commands. This is the ordinary single-loop design, and its redundant variant is fixed priority, in which a trusted controller overrides the others whenever a condition is met, as in the Simplex architecture \cite{seto1998}. An autocracy is as good as its ruler, and the ruler must be chosen in advance.

\textit{Direct democracy and its relatives.} The median or the majority of the candidate commands is applied \cite{yeh1996}. A majority of independent, competent voters is more likely to be right than any one of them, but the guarantee fails when the voters share their errors \cite{ladha1992,list2001}, and software versions written independently fail on the same inputs more often than independence predicts \cite{knight1986}. Two simpler relatives fare worse with real-valued commands. Under plurality rule, only first choices are counted, every seat votes for its own proposal, and the tie-break decides. Under compromise, the proposals are averaged, and one extreme seat moves the result.

\textit{Meritocracy.} The votes are weighted by the record of each seat on past data, or by a trained function of the operating condition, as in learned gating \cite{jacobs1991,wolpert1998}. The weights are fixed before the faults that they must survive are known.

\textit{Rotating office.} Under supervisory switching, a monitor compares the performance of the candidates and hands authority to the one that scores best, which keeps it until another candidate does better \cite{morse1996,narendra1997,hespanha2003,liberzon1999}.

\textit{Technocracy.} No seat is heard, and the command that minimizes the worst-case cost on the model is applied directly.

\textit{Constitutional forms.} An election confers provisional authority on an incumbent. One losing seat, the challenger, can appeal to a court, which is a model-based audit that compares the predicted cost of the two commands and overturns the election only if the challenger is better by a margin. In animal groups and human crowds, a minority can hold the decisive information \cite{couzin2005,prelec2017}, and the appeal is the channel through which it is heard. The constitutional democracy uses equal votes, the constitutional meritocracy uses weighted votes, and the constitutional monarchy, which appears in the second and third studies, replaces the election by a fixed incumbent. Two further institutions are added in the later studies. Rules of evidence decide what the court can be told, and disqualification from office removes seats that a residual test finds faulty, in the manner of fault detection and isolation \cite{frank1990,isermann2005}.

The constitutional forms of the feedback loop borrow the arrangement of a constitutional state: a court that can overrule the majority, and limits that neither the majority nor the court can override. The names of the forms are old. The tinted band of each card in Fig.~\ref{fig:regimes} gives the origin of the name and one historical example beside a photograph of a related place or object, and Appendix~\ref{app:dict} gives the sources. The error ratios in Fig.~\ref{fig:regimes} are those of the first study, for sound measurements and learned seats; they are discussed with that study, and the question of which form is better is taken up again after the third.

\section{A Parliament of Five Controllers}
\begin{figure*}
\centerline{\includegraphics[width=\textwidth]{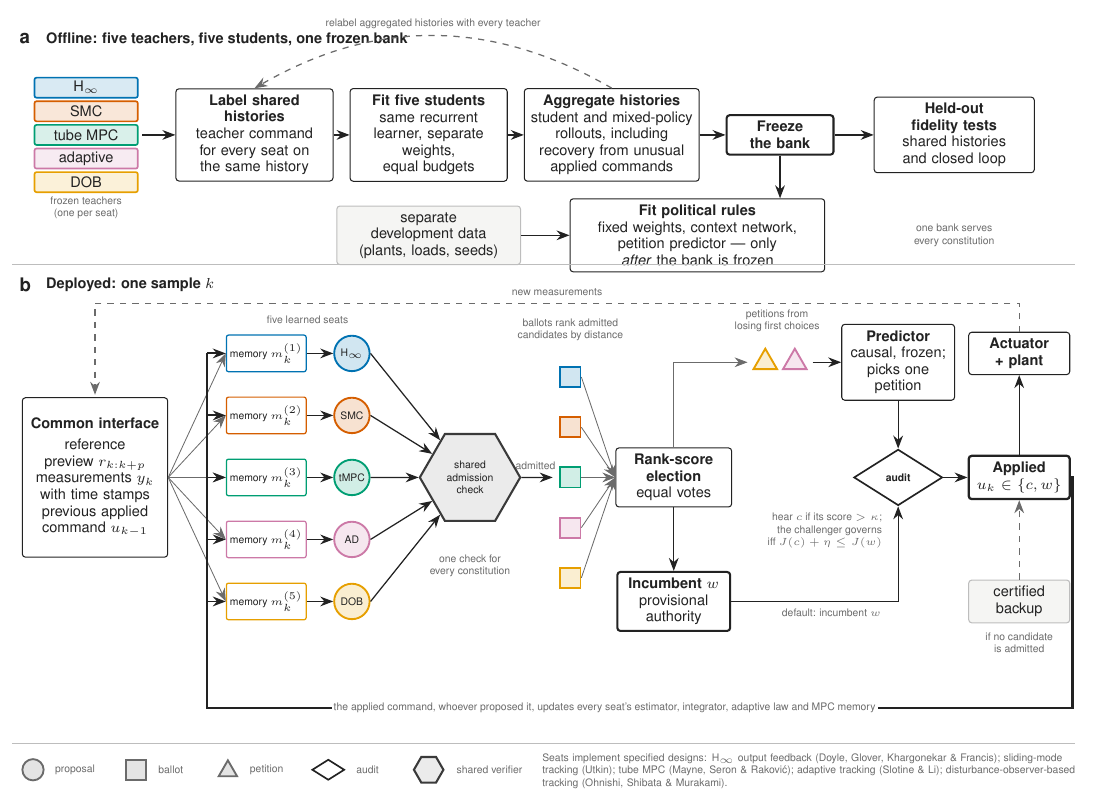}}
\caption{Architecture of the redundant loop in the first study. (a) Offline preparation. Five model-based controllers, called teachers, label shared histories, and five recurrent networks with one architecture, called students, are fitted to imitate them and then frozen. The tuned parts of the arbitration rules are fitted afterward on separate development data. (b) One deployed sample. Each seat proposes a command (circles), a shared admission check (hexagon) removes proposals that cannot be certified as safe, the admitted proposals are ranked by every seat (squares), one losing proposal can petition (triangles), and a model-based audit (diamond) decides whether the petitioner replaces the election winner. The applied command updates the memory of every seat. The labels denote the $\mathcal{H}_\infty$ design, sliding-mode control (SMC), tube model predictive control (MPC, tMPC), the adaptive design (AD), and the disturbance observer (DOB).\label{fig:gov}}
\end{figure*}

Fig.~\ref{fig:gov} shows the loop of the first study in detail. The seats are prepared offline (Fig.~\ref{fig:gov}(a)). Five model-based controllers, called teachers, label shared histories of the loop, five recurrent networks of one architecture, called students, are fitted to imitate them, and the bank of students is frozen. Only then are the tuned parts of the arbitration rules, namely the voting weights, the context network, and the predictor that selects the challenger, fitted on separate development data, so that one bank of seats serves every form of government. In one deployed sample (Fig.~\ref{fig:gov}(b)), a common interface supplies every seat with the same reference preview and the same measurements. Each seat keeps its own memory and proposes a command. A shared admission check removes the proposals that cannot be certified as safe, and the admitted proposals are ranked by every seat. The rank-score election selects the incumbent, the losing seats petition, the predictor selects one petition, and the audit decides between that challenger and the incumbent. If no proposal is admitted, a certified backup command is applied. The applied command is reported to every seat, so that the internal states of all seats follow the command that is actually applied.

\begin{figure*}
\centerline{\includegraphics[width=\textwidth]{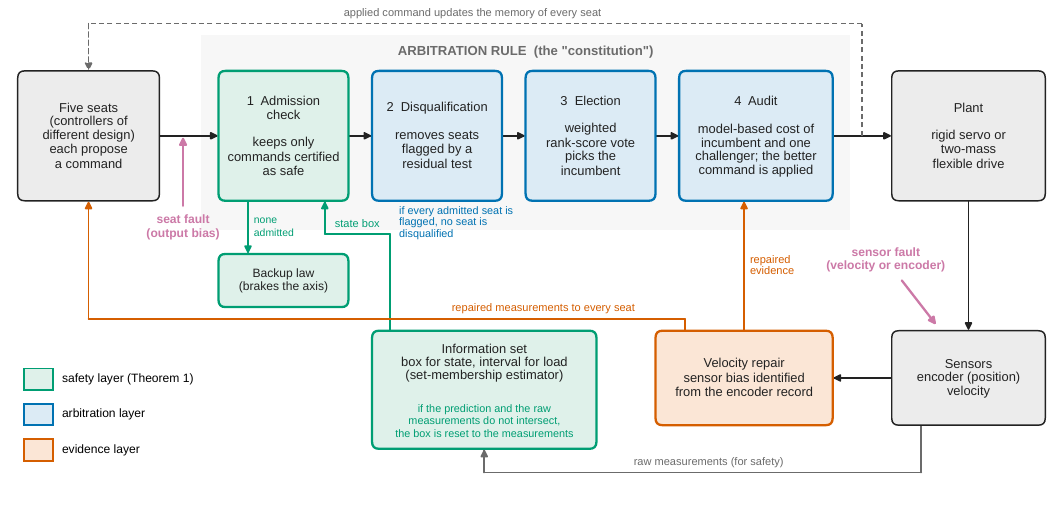}}
\caption{The complete constitution of the third study and the order of operations in one sample. Five controllers, called seats, each propose a command. The admission check comes first and passes only commands that keep the axis inside a certified set for every state in the information set; if no command is admitted, the backup law brakes the axis. Seats flagged by a residual test are then disqualified, an election among the remaining admitted commands selects the incumbent, and an audit decides whether one challenger replaces the incumbent. If the residual test flags every seat whose command is admitted, no seat is disqualified in that sample, and the election and the audit proceed among all admitted commands. If the one-step prediction of the state box and the box of the raw measurements do not intersect, which can happen only when the declared model is violated, the information set is reset to the measurement box and the sample is counted as inconsistent; the admission check and the backup law then use the reset box, and Theorem~\ref{thm:safety} does not apply to that sample. Both behaviors are verified by tests of the code and by a re-run of the locked test episodes of the third study for the repaired audit, which reproduces the stored results exactly. Of its \val{ec_n_samples} samples, \val{ec_susp_total} had every admitted seat flagged, at most \val{ec_susp_max}\% in any condition. The intersection was empty only under sensor faults, in \val{ec_box_vout}\% of the samples with a velocity offset beyond the declared bound and in \val{ec_box_qstep}\% with an encoder offset. A command was admitted in every sample, so that the backup law was never applied. Green marks the safety layer, to which Theorem~\ref{thm:safety} applies, blue marks the arbitration layer, and orange marks the evidence layer. The safety layer uses the raw measurements. The seats and the audit use the repaired velocity. Seat faults bias the proposals, and sensor faults corrupt measurements that all seats, the information set, and the audit share.\label{fig:arch}}
\end{figure*}

Fig.~\ref{fig:arch} shows the complete constitution of the third study and fixes the order of operations at every sample. First, the admission check removes the nominations that cannot be certified as safe; if none remains, the backup law is applied. Second, seats flagged by a residual test are disqualified. Third, the remaining admitted nominations are put to the election, and the winner holds provisional authority as the incumbent. Fourth, the challenger is heard by the audit. If the challenger is better by a margin, it replaces the incumbent.

Admission precedes every other step. The election and the audit therefore choose only among commands that are already certified, and no outcome of either can violate a limit. The first study uses the admission check, the election, and the audit. The second study adds a test of the evidence used by the audit. The third study adds disqualification and the velocity repair shown in orange in Fig.~\ref{fig:arch}.

A rule that maps the five nominations to one command is called a constitution in this paper. All forms of government in Fig.~\ref{fig:regimes} are constitutions in this sense, and they can be compared on equal terms because they share the seats, the measurements, the admission check, and the audit budget.

\section{The Benchmark}
\subsection{Plants and Declared Model}
The first plant is a servo axis with sample time $T=2$~ms. With position $q_k$ (rad), velocity $v_k$ (rad/s), command $u_k$ (N$\,$m), inverse inertia $\theta$ (rad/(s$^2\,$N$\,$m)), and a lumped load $\ell_k$ (N$\,$m) that collects external torque, friction, and torque noise and is constant over a sample, the dynamics are
\begin{align}
v_{k+1} &= v_k + T\theta\,(u_k-\ell_k), \label{eq:v}\\
q_{k+1} &= q_k + Tv_k + \tfrac{1}{2}T^2\theta\,(u_k-\ell_k). \label{eq:q}
\end{align}
The designer does not know $\theta$ or $\ell_k$ but declares bounds: $\theta\in[\theta_-,\theta_+]$ with $\theta_+=2\theta_-$, a load magnitude $|\ell_k|\le\lb=0.8$~N$\,$m, a load change of at most 0.075~N$\,$m per sample, and measurement errors of at most $\bar n_q=0.2$~mrad in position and $\bar n_v=0.3$~rad/s in velocity. The command is limited to $\ub=2$~N$\,$m, and the task is to track a reference while position and velocity remain within $Q=3$~rad and $V=20$~rad/s. These bounds are called the declared model. Every guarantee in this paper is conditional on it, and each study counts how often it is violated.

Two further plants test what happens when the declared model is structurally wrong. A gravity-loaded link, used in the first study, adds a position-dependent gravity torque and Coulomb friction to the load. A two-mass flexible drive, used in the second and third studies, connects the motor to a load through a compliant shaft with an antiresonance of \val{c2_flex_fa}~Hz. Position and velocity are measured on the motor, and every controller, the admission check, and the audit continue to model the plant as the rigid axis of \eqref{eq:v} and \eqref{eq:q}. Equations and parameter ranges of the three plants are given in Appendix~\ref{app:plants}.

\subsection{Seats}
The five seats are deliberately different designs: an \Hinf{} controller \cite{doyle1989}, an integral sliding-mode controller \cite{utkin1977}, a tube model predictive controller \cite{mayne2005}, an adaptive controller \cite{slotine1987}, and a disturbance-observer controller \cite{ohnishi1996,sariyildiz2015}. Details are given in Appendix~\ref{app:seats}. In the first study the seats are recurrent networks trained to imitate these five controllers \cite{ross2011}, which makes their errors correlated outside the training range. In the second and third studies the seats are the five original controllers.

\subsection{Faults}
Two classes of faults are injected. A seat fault adds a bias of 0.2--0.6~N$\,$m to the output of a seat for 20--200~ms; 30\% of seat faults strike four seats at once with the same bias, and 70\% strike one seat. A sensor fault corrupts a measurement that all seats, the admission check, and the audit share: a velocity offset larger than the declared bound, a velocity bias inside the declared bound, or an encoder offset of 1--5~mrad. Seat faults test whether a rule can find the healthy command. Sensor faults test whether the rule itself can be misled.

\section{A Bill of Rights: Safety Before Arbitration}\label{sec:bill}
A bill of rights lists what no government can do, whoever holds office. For a feedback loop, the corresponding rights are the position and velocity limits of the plant. Forms of government can be compared freely only if none of them can violate the limits. Safety is therefore enforced before any vote is taken, in the manner of a safety filter \cite{ames2017,wabersich2021}. This section states the admission check, the backup law, and the conditions under which the limits hold, so that the guarantee can be verified from the paper alone.

\subsection{Information Set}
The true state is not known. A set-membership estimator \cite{bertsekas1971} maintains a box $B_k=[\qlo_k,\qhi_k]\times[\vlo_k,\vhi_k]$ that contains every state consistent with the measurements and the declared model. With the measurement box $M_k=[y^q_k\pm\bar n_q]\times[y^v_k\pm\bar n_v]$ and the largest and smallest accelerations that a command $u$ can produce,
\begin{equation}
\overline a(u)=\max_{\theta,\ell}\theta\,(u-\ell),\qquad \underline a(u)=\min_{\theta,\ell}\theta\,(u-\ell), \label{eq:acc}
\end{equation}
taken over $\theta\in[\theta_-,\theta_+]$ and $|\ell|\le\lb$, the one-step prediction of a box is
\begin{align}
\mathrm{Pred}(B,u)={}&\bigl[\qlo+T\vlo+\tfrac12T^2\underline a(u),\ \qhi+T\vhi+\tfrac12T^2\overline a(u)\bigr]\notag\\
&\times\bigl[\vlo+T\underline a(u),\ \vhi+T\overline a(u)\bigr], \label{eq:pred}
\end{align}
and the estimator sets $B_{k+1}=\mathrm{Pred}(B_k,u_k)\cap M_{k+1}$. Because \eqref{eq:v} and \eqref{eq:q} are increasing in the state and in the acceleration, the successor of every state in $B_k$ lies in $\mathrm{Pred}(B_k,u_k)$, and it lies in $M_{k+1}$ by the measurement bounds. The box therefore contains the true state at every sample as long as the declared model holds. If the intersection is empty, which the declared model excludes, the estimator restarts from $B_{k+1}=M_{k+1}$ (Fig.~\ref{fig:arch}).

\subsection{Certified Set}
Let $a_b=\theta_-(\ub-\lb)=\val{ab}$~rad/s$^2$ be the braking deceleration that is available for every inertia and load, and let $a_s=\theta_+(\ub+\lb)=\val{as}$~rad/s$^2$ be the largest magnitude of acceleration. A state moving toward the upper limit at velocity $v>0$ travels at most $Tv$ during the sample in which braking is commanded and at most $v^2/(2a_b)$ while it brakes. With $\psi(s)=Ts+s^2/(2a_b)$, the two functions
\begin{equation}
\begin{split}
h^+(q,v)&=q+\psi(\max(v,0)),\\
h^-(q,v)&=q-\psi(\max(-v,0))
\end{split}\label{eq:h}
\end{equation}
bound the position that is reached before the axis can be stopped. A box is called certified if its widths are at most $2\bar n_q$ and $2\bar n_v$ and
\begin{equation}
h^+(\qhi,\vhi)\le Q,\quad h^-(\qlo,\vlo)\ge-Q,\quad \vhi\le V,\quad \vlo\ge-V. \label{eq:cert}
\end{equation}
Every state in a certified box is within the limits, because $q\le h^+(q,v)$ and $q\ge h^-(q,v)$. Fig.~\ref{fig:env}(a) shows the set of states that satisfy \eqref{eq:cert}. It is the rectangle of the limits with two corners removed, namely the states that move toward a limit too fast to stop.

\subsection{Admission Check and Backup Law}
\begin{figure*}
\centerline{\includegraphics[width=\textwidth]{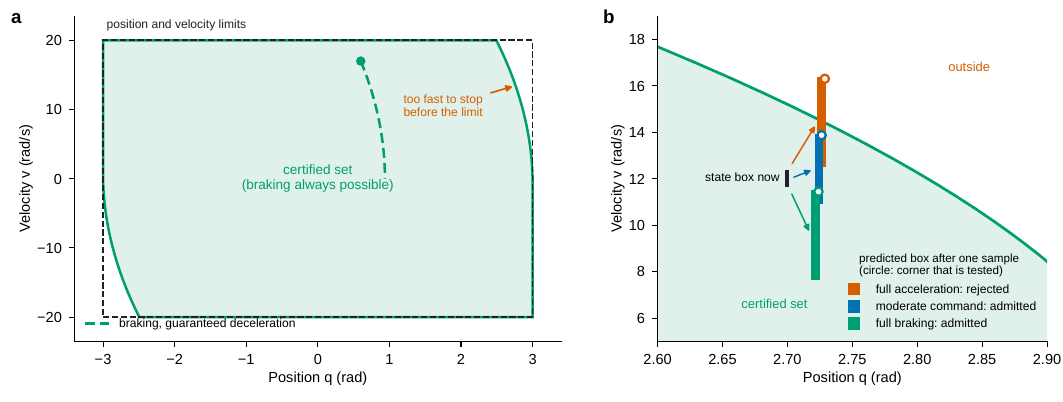}}
\caption{Certified set and admission check. (a) States that satisfy the certification inequalities \eqref{eq:cert} for the benchmark, in the plane of position and velocity. The dashed rectangle marks the position and velocity limits. The two removed corners contain the states that move toward a position limit too fast to be stopped by the guaranteed deceleration, and the dashed curve is a braking trajectory at that deceleration. (b) Detail near the upper position limit, to scale. The black bar is the box of states consistent with the measurements at one sample. For three commands, the colored bars are the boxes predicted one sample later over all inertias and loads of the declared model, and the circle marks the corner at which the upper inequality is tested. Full acceleration is rejected because that corner leaves the certified set. The other two commands are admitted.\label{fig:env}}
\end{figure*}

A command $u$ with $|u|\le\ub$ is admitted at $B_k$ if the box $\mathrm{Pred}(B_k,u)$ satisfies the four inequalities \eqref{eq:cert}. The check costs four inequalities per nomination. Since $h^+$ and $h^-$ are nondecreasing in both arguments, the inequalities at the two extreme corners of the predicted box imply the same inequalities for the successor of every state in $B_k$, for every inertia and load in the declared model (Fig.~\ref{fig:env}(b)).

If no nomination is admitted, the backup law $\beta(B)$ is applied. With the margins
\begin{align}
\delta_v&=Ta_s, \label{eq:dv}\\
\delta_h&=TV\Bigl(1+\frac{a_s}{a_b}\Bigr)+\frac32T^2a_s+\frac{T^2a_s^2}{2a_b}, \label{eq:dh}
\end{align}
which bound the change of $|v|$ and the increase of $h^+$ in one sample, the backup law is, in order of priority,
\begin{equation}
\beta(B)=\begin{cases}
-\ub & \text{if } \vhi>V-\delta_v,\\
+\ub & \text{if } \vlo<-V+\delta_v,\\
-\ub & \text{if } h^+(\qhi,\vhi)>Q-\delta_h,\\
+\ub & \text{if } h^-(\qlo,\vlo)<-Q+\delta_h,\\
\mathrm{sat}_{\ub}\bigl(-0.1\,(\vlo+\vhi)\bigr) & \text{otherwise.}
\end{cases} \label{eq:backup}
\end{equation}
The backup law brakes at full torque near a limit and damps the motion elsewhere.

\subsection{Conditions and Guarantee}
The guarantee requires three inequalities among the sample time, the limits, and the declared bounds:
\begin{align}
\ub&>\lb, \label{eq:P1}\\
V&\ge2\delta_v+2\bar n_v, \label{eq:P2}\\
2Q&\ge2\delta_h+2\bar n_q+\psi(V). \label{eq:P3}
\end{align}
Condition \eqref{eq:P1} states that the actuator can overcome the load, so that $a_b>0$. Condition \eqref{eq:P2} states that the velocity range is wide enough for full braking near one velocity limit not to reach the other within a sample. Condition \eqref{eq:P3} states that the travel is long enough for the braking zones of the two position limits not to overlap. For the benchmark, $\delta_v=\val{dv}$~rad/s, $\delta_h=\val{dh}$~rad, and $\psi(V)=\val{psiV}$~rad, so that \eqref{eq:P1} reads $2>0.8$, \eqref{eq:P2} reads $20\ge8.6$, and \eqref{eq:P3} reads $6\ge1.02$.

\begin{theorem}[Safety for Every Arbitration Rule]\label{thm:safety}
Suppose that the plant satisfies \eqref{eq:v} and \eqref{eq:q} with $\theta\in[\theta_-,\theta_+]$, $|\ell_k|\le\lb$, and measurement errors bounded by $\bar n_q$ and $\bar n_v$, and that \eqref{eq:P1}--\eqref{eq:P3} hold. If the initial box $B_0$ is certified and, at every sample, the applied command is either admitted at $B_k$ or equal to $\beta(B_k)$, then $B_k$ is certified for all $k$, and $|q(t)|\le Q$, $|v(t)|\le V$, and $|u(t)|\le\ub$ for all $t\ge0$, including the times between samples. The conclusion holds for every rule that selects among admitted commands and for every sequence of selections.
\end{theorem}

The proof is given in Appendix~\ref{app:proof}. It has three steps. An admitted command leads to a certified box by the monotonicity argument above. The backup law is itself admitted at every certified box under \eqref{eq:P1}--\eqref{eq:P3}, so that a safe command always exists. Between samples the acceleration is constant, the velocity is linear in time, and the position either is monotone or reverses once, and the reversal is covered by the term $Ts$ of $\psi$.

Three remarks delimit the guarantee. First, a rule cannot gain performance by trading away safety, because the admission check is the same for all rules. The theorem is silent about tracking, which remains an empirical question. Second, the theorem concerns the plant of the declared model. With all five seats replaced by adversarial command generators on that plant, the backup law acts in \val{env_backup_min}--\val{env_backup_max}\% of samples, and the limits hold. Third, the premises fail by construction when a sensor fault exceeds the declared measurement bound and can fail on the two-mass drive, where the shaft torque is part of the load and is not constant over a sample. In the cells of the second study with velocity offsets beyond the bound or with encoder offsets, the true state lies outside the box in \val{c2_unsound_servo_vout}--\val{c2_unsound_flex_vout}\% of samples. No limit is violated in any run of the second and third studies, including those cells. In those cells this is an observation in simulation and not a consequence of Theorem~\ref{thm:safety}.

\section{Elections and the Court of Appeal}
\subsection{Electing a Command}
Commands are real numbers, so an election needs ballots that compare them. Each seat ranks the admitted nominations by their distance from its own nomination and awards rank scores, and the nomination with the largest total wins \cite{fishburn1976}. With fixed weights, the scores of each seat are multiplied by a weight learned from its record on development data. Appendix~\ref{app:voting} gives the construction and the proofs of two properties. With five seats and equal weights, an extreme nomination never outscores the median. With equal weights, a nomination that every other seat ranks uniquely last cannot win.

These properties protect against one kind of single fault only. A faulty nomination is outvoted when it lies farther from every healthy nomination than the healthy nominations lie from each other, as in case B of Fig.~\ref{fig:pair}. A fault that biases a seat by less than the spread of the healthy nominations can leave the faulty command near the center of the proposals, where it can be elected. And the election offers no protection when a fault is shared by a majority, because the faulty nominations then rank each other first.

\subsection{The Court: Auditing a Challenger}
The audit is the court of the constitution. It gives a losing nomination a hearing. For a candidate command $a$ applied at the current sample and followed by a fixed tracking law, the audit computes
\begin{equation}
J(a)=\max_{(\theta,\,q,\,v,\,\ell)\,\in\,\mathcal{M}_k}\;\sum_{j=1}^{H}\bigl(e_j^2+w^2\dot e_j^2\bigr), \label{eq:J}
\end{equation}
where $e_j$ (rad) and $\dot e_j$ (rad/s) are the predicted position and velocity errors $j$ samples ahead, $H=25$ samples, $w=1/60$~s, and $\mathcal{M}_k$ is the audit model at sample $k$, which consists of a finite set of inertias, the vertices of the state box, and the load interval of the estimator, with the load held constant over the horizon. Because the prediction is affine in the uncertain quantities and the cost is convex, the maximum is attained at a vertex and is evaluated exactly in closed form. A challenger $c$ replaces the incumbent $i$ if and only if
\begin{equation}
J(c)+\eta\le J(i), \label{eq:appeal}
\end{equation}
where the margin $\eta\ge0$ places the burden of proof on the challenger, as an appeal court requires more than a tie to overturn a decision. Only one challenger is heard per sample, chosen by a small learned predictor, so that the verdict rests on two evaluations of \eqref{eq:J}, one for the incumbent and one for the challenger. The simulator that produced the results, which runs hundreds of episodes as one batch, evaluates \eqref{eq:J} for all admitted nominations in one vectorized call whenever an appeal is heard and discards the values that the verdict does not use. The verdicts are those of an implementation that evaluates the two commands only, and the measured cost of both variants is reported with the third study (Table~\ref{tab:timing}). The audit separates the two cases of Fig.~\ref{fig:pair} because it evaluates the commands against the state of the plant and not against each other.

\section{Three Studies and Their Protocol}
The three studies follow one protocol. Each asks one question, and each is run with an analysis plan that fixes the endpoint, the comparisons, the margins, and the claims before the test episodes are generated. Appendix~\ref{app:honest} describes the protocol, lists the deviations from the plans, and identifies the analyses that are added after a test. The endpoint in all studies is the mean squared tracking error of an episode of 4~s, normalized by the reference. Rules are compared on identical episodes by the ratio of geometric means, with 95\% bootstrap intervals, and a claim of superiority requires the interval to lie beyond a margin of 5\%.

\section{First Study: Direct Democracy Against Constitutional Democracy}
The first study sets a direct democracy against a constitutional democracy. The direct democracy is the equal vote. The constitutional democracy adds the court to it: one losing proposal is heard at every sample, and the audit decides. Both are compared with about 20 other rules, which include every form of government in Fig.~\ref{fig:regimes}, on the rigid servo with learned seats. The test consists of \val{n_per_cond} episodes in each of four conditions: typical parameters, the full declared range of inertia and load, and each of these with seat faults.

\begin{figure*}
\centerline{\includegraphics[width=0.9\textwidth]{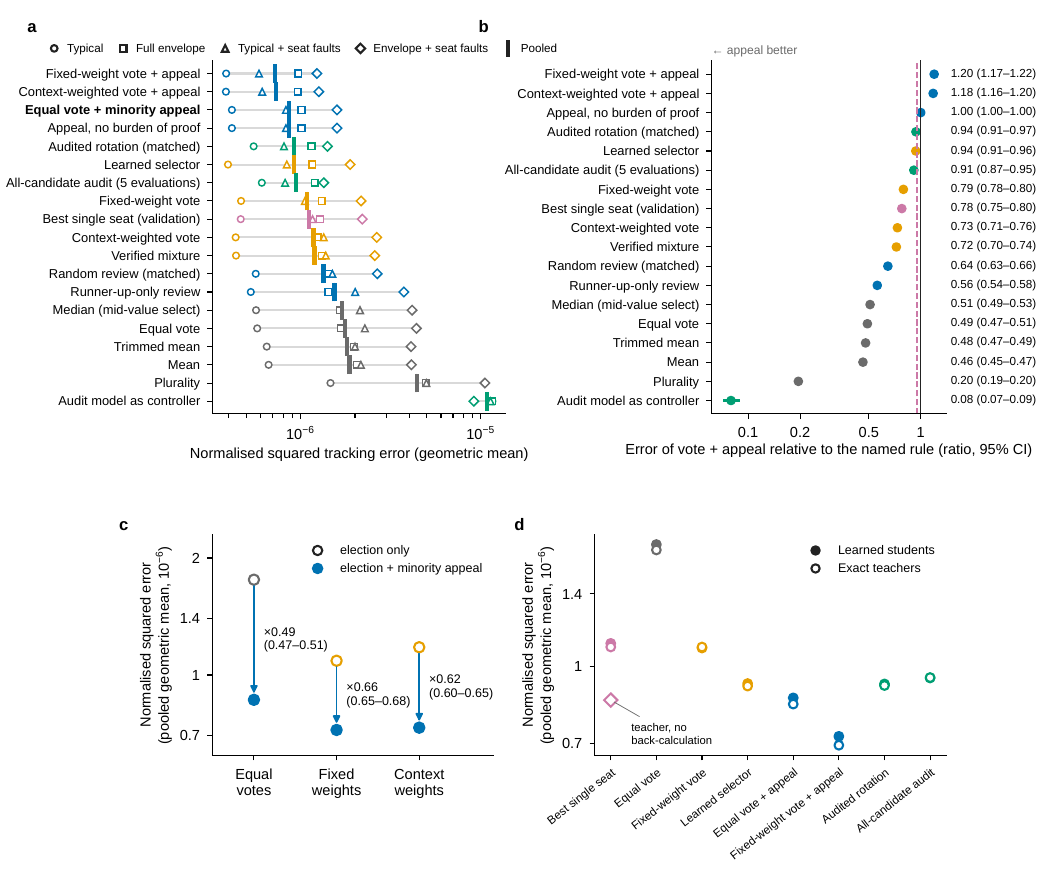}}
\caption{Results of the first study. The test comprises \val{n_per_cond} episodes per condition with learned seats and three training replicates. (a) Geometric-mean normalized squared tracking error of each rule by condition and pooled. Blue marks rules with an appeal, gray marks voting and averaging, orange marks learned trust, purple marks a single ruler, and green marks an audit without an election. (b) Error of the equal vote with appeal relative to each rule, as a paired geometric-mean ratio with a 95\% bootstrap confidence interval (CI). The dashed line is the superiority margin of 5\%. (c) Effect of adding the appeal under three electoral rules. (d) The same rules with learned seats and with the original controllers. The best single seat is shown as implemented in the common interface, with back-calculation, which handicaps it under faults.\label{fig:first}}
\end{figure*}

The main result is shown in Fig.~\ref{fig:first}. Adding the court to the direct democracy reduces the error to \val{r_vote} of its value (95\% interval \val{ci_vote}), and the root-mean-square error falls from \val{rms_student_vote} to \val{rms_student_appeal}~mrad. The reduction is present without faults and larger with them, it appears with the original controllers as well as with their learned copies, and it appears under every electoral rule tested: the error falls to \val{f_vote} of its value under equal votes, \val{f_republic} under the fixed weights of the meritocracy, and \val{f_context} under weights that depend on the operating condition.

The claim fixed in advance, that the constitutional democracy is the best form of government, does not hold. It exceeds \val{n_rivals_beaten} of \val{n_rivals} rivals by the prespecified margin, but two rules that combine learned weights with the court are better. The constitutional meritocracy, which is labeled as the fixed-weight vote with appeal in Fig.~\ref{fig:first} and as the weighted audit in the later figures, has the lowest error (the constitutional democracy has \val{c_republic_appeal} times its error). Three further observations identify the parts that matter. Hearing a challenger that is far from the consensus is essential: reviewing only the runner-up leaves the error at \val{r_vote_runnerup} of that of the direct democracy, and reviewing a random petition at \val{r_vote_random}. The electoral system contributes little on average: a rotating office under the same court comes within a few percent (ratio \val{c_switch_matched}). And the court is useful as a judge and poor as a ruler: the technocracy, which applies the minimizer of the audit model directly, has \val{fold_minimax_inv} times the error, because a worst case over wide declared bounds is a weak basis for generating a command and a sufficient basis for ranking two.

Among the forms without a court, the ranking of Fig.~\ref{fig:regimes} is instructive. Plurality rule is far worse than the direct democracy, because real-valued proposals almost never coincide and the tie-break decides. Compromise is no better than the vote. The meritocracy and the autocracy of the best single seat have similar errors, which is consistent with the fact that the learned weights place \val{w_hinf_share}\% of the total weight on the seat that the autocracy selects.

As tuned, the appeal is not a rare event. A challenger is heard at every sample, and the incumbent is replaced in about half of all samples, with or without faults. In operation, the rule is a per-sample choice between the command of the majority and one other command, made by a model-based judge.

\subsection{Election or Rotating Office}
\begin{figure*}
\centerline{\includegraphics[width=0.9\textwidth]{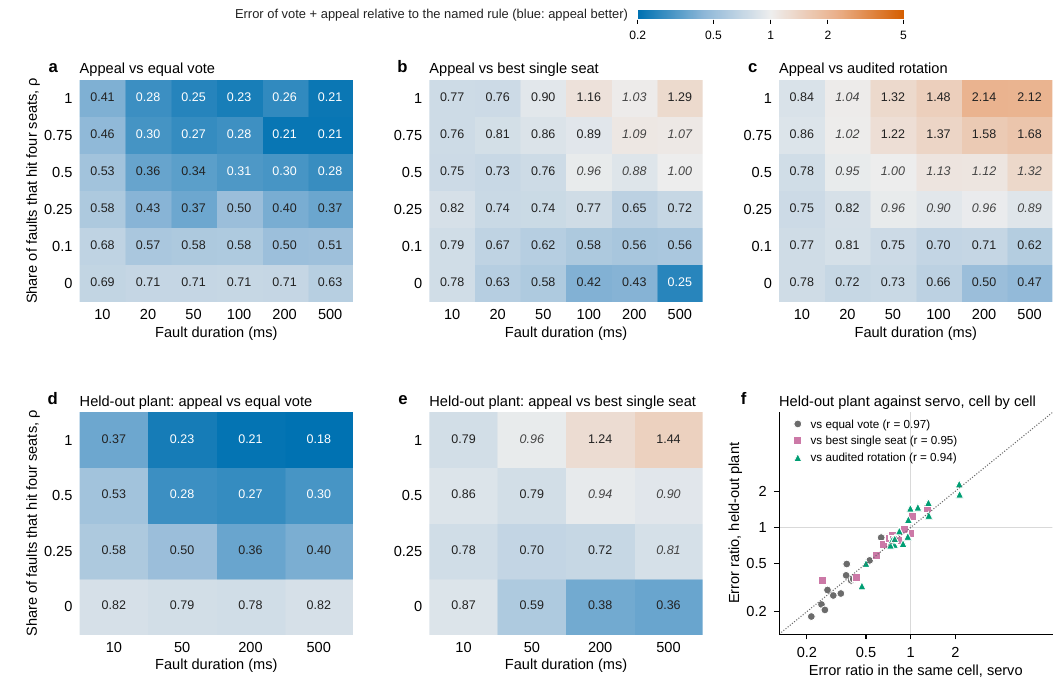}}
\caption{Dependence of the first-study result on the kind of fault. (a)--(c) Error of the equal vote with appeal relative to the equal vote, to the best single seat as implemented in the common interface, and to audited rotation on the rigid servo, as a function of the share of faults that strike four seats and of the fault duration. Numbers are ratios, and gray italic numbers have a 95\% bootstrap interval that includes 1. (d), (e) The same on the gravity-loaded link, a plant with a position-dependent gravity torque of amplitude 0.15--0.35~N$\,$m and Coulomb friction that no tuned component has seen. (f) The ratio in each cell on the link against the ratio in the same cell on the servo, with correlation coefficients $r$ of the logarithms.\label{fig:phase}}
\end{figure*}

Fig.~\ref{fig:phase} varies the share $\rho$ of seat faults that strike four seats and the duration of the faults. The appeal improves on the plain vote in all \val{ph_vote_ncell} combinations. Its comparison with the rotating office, labeled audited rotation in the figure, changes sign: an incumbent that is reelected at every sample is the better default when single faults dominate, and a ruler that keeps authority after winning an audit is better when the majority is wrong for long periods, with a crossover near $\rho=0.5$ and ratios between \val{ph_switch_matched_min} and \val{ph_switch_matched_max}. The value of an election thus depends on how often the majority is right, as the jury theorems suggest \cite{ladha1992}. The same pattern appears on the gravity-loaded link, which no tuned component has seen (Fig.~\ref{fig:phase}(d)--(f)). The planned test of transfer to the link, a sign test on a fitted model, shows no transfer beyond a constant, and the cell-by-cell agreement in Fig.~\ref{fig:phase}(f) is a descriptive analysis added after the test.

\subsection{A Fair Autocrat}
The comparison with an autocrat, a single controller that rules alone, requires care, and the first study initially gets it wrong. In the common interface, the integral states of every seat follow the applied command by back-calculation \cite{hanus1987}. A seat that rules alone and suffers an output bias is thereby told about its own bias and cannot reject it as a disturbance. With back-calculation switched off, the error of the best single seat under faults falls sharply, and the constitutional democracy is no longer better than that seat (ratio \val{sens_appeal_vs_solo_nobc}). Only the constitutional meritocracy retains an advantage (\val{sens_republic_appeal_vs_solo_nobc}). This correction is made after the test and motivates the second study.

\section{Second Study: When the Court Is Deceived}
The second study puts the winner of the first study on trial. The constitutional meritocracy, labeled the weighted audit in Fig.~\ref{fig:second}, is tested with every tuned component frozen, on fresh episodes, on the two-mass drive as well as the rigid servo, with sensor faults as well as seat faults, and with the original controllers as seats. Each plant is run without faults, with seat faults, and with seat faults combined with one of the three sensor faults, which gives ten cells of \val{c2_n_cell} episodes. Three comparators are selected for each plant on development data. The first is an autocrat, the best standalone controller without back-calculation. The second is impeachment without a court, a residual-based supervisor that excludes seats whose nominations depart from a model-based reference command \cite{frank1990}. The third is a constitutional monarchy, a fixed incumbent that is challenged and audited exactly as an election winner is, so that only the election differs. The cell that combines the two-mass drive with a velocity offset beyond the declared bound is designated as primary before the test.

\subsection{An Audit Is Only as Good as Its Evidence}
\begin{figure*}
\centerline{\includegraphics[width=0.86\textwidth]{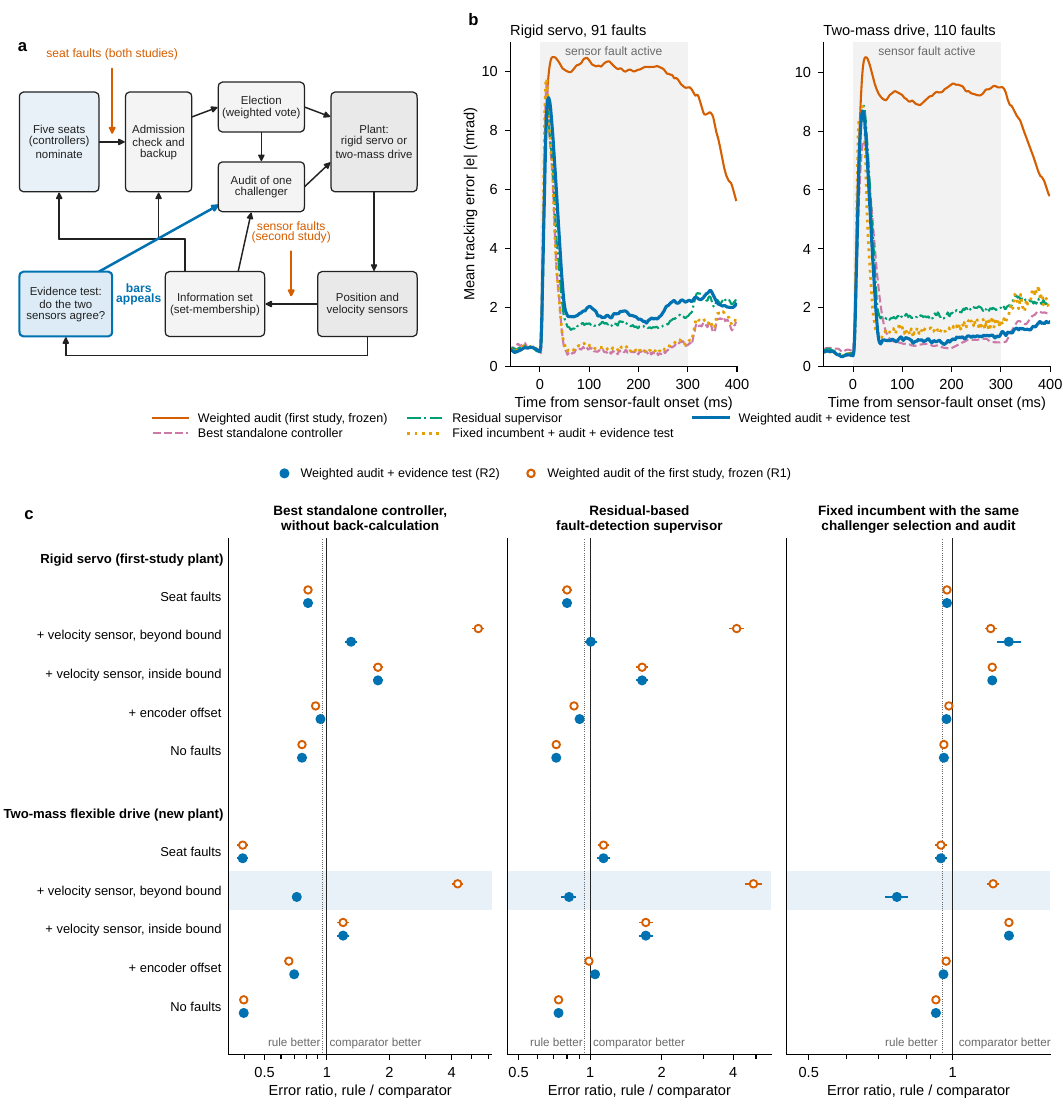}}
\caption{Results of the second study. (a) Where the two classes of faults enter the loop and what the evidence test gates. The admission check precedes the election and the audit, as in Fig.~\ref{fig:arch}. (b) Mean absolute tracking error around the onset of velocity-sensor faults beyond the declared bound that last at least 300~ms. Without a test of its evidence, the weighted audit, which is the constitutional meritocracy of the first study with all components frozen, is misled for the duration of the fault. With the evidence test, the error returns to the level of the comparators. (c) Error of the weighted audit without the evidence test (open symbols, R1) and with it (filled symbols, R2) relative to each of three comparators selected on development data, in all ten cells, as paired geometric-mean ratios with 95\% bootstrap intervals from \val{c2_n_cell} episodes per cell. The shaded band marks the primary cell, and the dotted line is the superiority margin of 5\%. The evidence test cannot help against a velocity bias inside the declared bound. The seats are the five original controllers.\label{fig:second}}
\end{figure*}

With seat faults alone, the weighted audit has less error than the preselected standalone controller on both plants (ratios \val{c2_R1_servo_seat_standalone} and \val{c2_R1_flex_seat_standalone}). With a velocity offset beyond the bound, it has \val{c2_R1_flex_vout_standalone} times the error of the standalone controller in the primary cell (Fig.~\ref{fig:second}). The mechanism is simple: the court is deceived by false evidence. The audit predicts from the measured velocity, an offset in that measurement makes the command that cancels the phantom motion look best, and the audit overturns the incumbent in its favor at sample after sample. The hearing, which halves the error of voting when its evidence is sound, becomes the largest source of error in the loop when its evidence is corrupted.

\subsection{A Rule of Evidence}
Courts exclude evidence that fails a test of reliability, and the audit can do the same. Between samples the acceleration of \eqref{eq:v} and \eqref{eq:q} is constant, so that $q_{j+1}-q_j=\tfrac{1}{2}T(v_j+v_{j+1})$ exactly. For measured position $y^q_k$ and velocity $y^v_k$, the declared model therefore implies, for every window of $n$ samples,
\begin{equation}
\Bigl|\bigl(y^q_k-y^q_{k-n}\bigr)-T\!\!\sum_{j=k-n}^{k-1}\!\!\tfrac{1}{2}\bigl(y^v_j+y^v_{j+1}\bigr)\Bigr|\le2\bar n_q+nT\bar n_v . \label{eq:evid}
\end{equation}
The evidence test bars appeals while \eqref{eq:evid} is violated for any of six window lengths and for 16 samples afterward. The test is a classical consistency relation between two sensors \cite{isermann2005}. It cannot fire while the declared model holds, because the identity behind \eqref{eq:evid} is exact for the rigid axis of \eqref{eq:v} and \eqref{eq:q}; on the two-mass drive the identity holds only up to the variation of the motor acceleration within a sample, a term that is quantified in Section~\ref{sec:repair}. The test has no tuned parameter. With the test, the weighted audit meets both prespecified claims in the primary cell: its error is \val{c2_R2_flex_vout_standalone} of that of the standalone controller, \val{c2_R2_flex_vout_residual} of that of the residual supervisor, and \val{c2_R2_flex_vout_fixed} of that of the fixed incumbent.

\subsection{What the Second Study Does Not Show}
The result in the primary cell is fragile, and the reasons are instructive. It depends on the voting weights: with the weights of the two other training replicates, the ratio to the standalone controller is \val{c2_primr_g1_standalone} and \val{c2_primr_g2_standalone}. It had been seen in a development pilot before the test. A velocity bias inside the declared bound is admissible evidence by definition, so that the test cannot fire, and the misled audit leaves \val{c2_R2_servo_vin_standalone} and \val{c2_R2_flex_vin_standalone} times the error of the standalone controller on the two plants. Pooled over the eight cells with faults, the residual supervisor has lower error than the weighted audit with the evidence test (ratio \val{c2_pool_R2_all_faulted_residual}). Finally, the standalone comparators are still handicapped by the common interface, because their observers are driven by the applied command, which contains the fault. When each controller is run as a truly standalone design whose memory is driven by its own command, an analysis added after the test, the disturbance-observer controller alone has lower error than the weighted audit under seat faults on both plants (ratios \val{c2_self_R1_servo_seat_4} and \val{c2_self_R1_flex_seat_4}), and a standalone controller chosen in hindsight for each cell is better than the weighted audit with the evidence test in \val{c2_self_n_R2worse} of the ten cells.

\section{Third Study: A Full Constitution Against the Expert Autocrat}
The second study suggests three amendments to the constitution: repair the evidence before it reaches the court, disqualify faulty seats from office, and measure the result against a true autocrat, a controller that runs alone without the handicaps of the common interface. The third study tests them together. Its outcome, in Table~\ref{tab:gate} and Figs.~\ref{fig:gate} and~\ref{fig:third}, is the main result of the paper.

\subsection{Repairing the Evidence}\label{sec:repair}
\begin{figure}
\centerline{\includegraphics[width=\columnwidth]{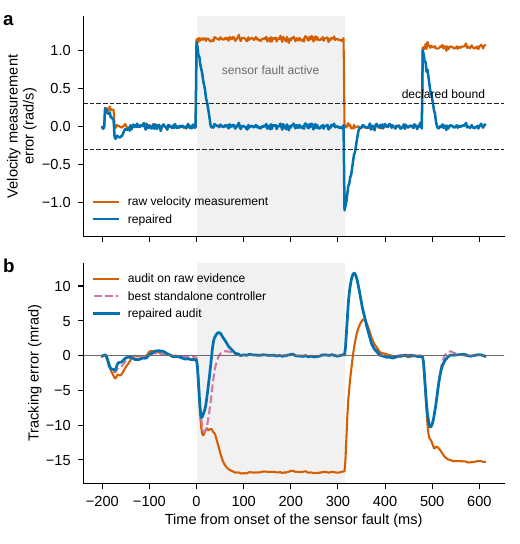}}
\caption{Velocity repair in one episode on the rigid servo. (a) Error of the raw and of the repaired velocity measurement around a sensor fault beyond the declared bound (shaded) and a second fault that starts 480~ms later. The repair identifies the bias from the encoder record over a window of 16 samples and removes it after a transient of that length. (b) Tracking error in the same episode. The weighted audit supplied with the raw measurement is misled for the duration of the fault. The repaired audit and the best standalone controller, a disturbance-observer design that also receives the repaired velocity, recover after the transient. The transient at the end of the fault is larger with the repair than without, because the repair removes a bias that is no longer present.\label{fig:repair}}
\end{figure}

The relation behind \eqref{eq:evid} can do more than raise an alarm. Over a window of $n$ samples, the mean error of the velocity measurement is
\begin{equation}
\hat b_k=\frac{1}{nT}\Bigl[T\!\!\sum_{j=k-n}^{k-1}\!\!\tfrac{1}{2}\bigl(y^v_j+y^v_{j+1}\bigr)-\bigl(y^q_k-y^q_{k-n}\bigr)\Bigr], \label{eq:bias}
\end{equation}
up to an error of at most $2\bar n_q/(nT)$, which is 0.0125~rad/s for $n=16$. Two qualifications apply. First, the bound rests on the identity behind \eqref{eq:evid}: under \eqref{eq:v} and \eqref{eq:q} the acceleration is constant within a sample, so that the trapezoidal sum reproduces the encoder increment exactly. On the two-mass drive the motor acceleration varies within a sample, and the trapezoidal sum adds an error of about $T/(12n)$ times the change of the motor acceleration over the window, that is, at most about \val{rep_err_bound_flex}~rad/s while the acceleration stays within its declared magnitude $a_s$, and in practice much smaller: in 30 additional episodes of each cell of the two plants without encoder faults, an analysis added in revision, the identification error of \eqref{eq:bias} stayed below \val{rep_err_servo}~rad/s on the rigid servo and below \val{rep_err_flex}~rad/s on the two-mass drive. Second, the repair takes the encoder as its reference and therefore inherits any fault of the encoder. The repaired velocity $y^v_k-\hat b_k$ is supplied to every seat and to the audit, while the admission check keeps the raw measurements, so that Theorem~\ref{thm:safety} is unaffected. Fig.~\ref{fig:repair} shows the repair at work in one episode. The repair is a moving-average estimate of a sensor bias. It lags by its window of 32~ms, which is visible as a transient at the onset and at the end of each fault, and it cannot correct an encoder offset.

\subsection{Disqualification From Office}
Seats flagged by the residual test of the second study are removed from the ballot before the election, unless that would remove every admitted command (Fig.~\ref{fig:arch}), and the voting weights are retuned separately for each plant on development episodes, with the same allowance of 40 evaluations as every other tuned rule. All other parts, namely the five controllers, the audit and its challenger predictor, the residual test, the repair, and the admission check, are those of the earlier studies, and those with tuned parameters were tuned on the rigid servo. The resulting rule, called the repaired audit, consists of velocity repair, disqualification, the fixed-weight vote, and the audit of \eqref{eq:J} and \eqref{eq:appeal}. It is the rule drawn in Fig.~\ref{fig:arch}. In the vocabulary of this paper it is a constitutional meritocracy with rules of evidence.

\subsection{Criterion and Outcome}
The comparator is the expert autocrat, the best truly standalone controller of each cell, chosen in hindsight among the five controllers with raw and with repaired velocity. A standalone controller here has no back-calculation, and its memory is driven by its own command. The choice in hindsight cannot be made by a designer in advance and is the strictest available. The criterion fixed before the test requires the repaired audit to have, with 95\% confidence, at least 5\% less error in each of the eight cells with faults and at most 5\% more in the two cells without faults.

\begin{figure*}
\centerline{\includegraphics[width=0.95\textwidth]{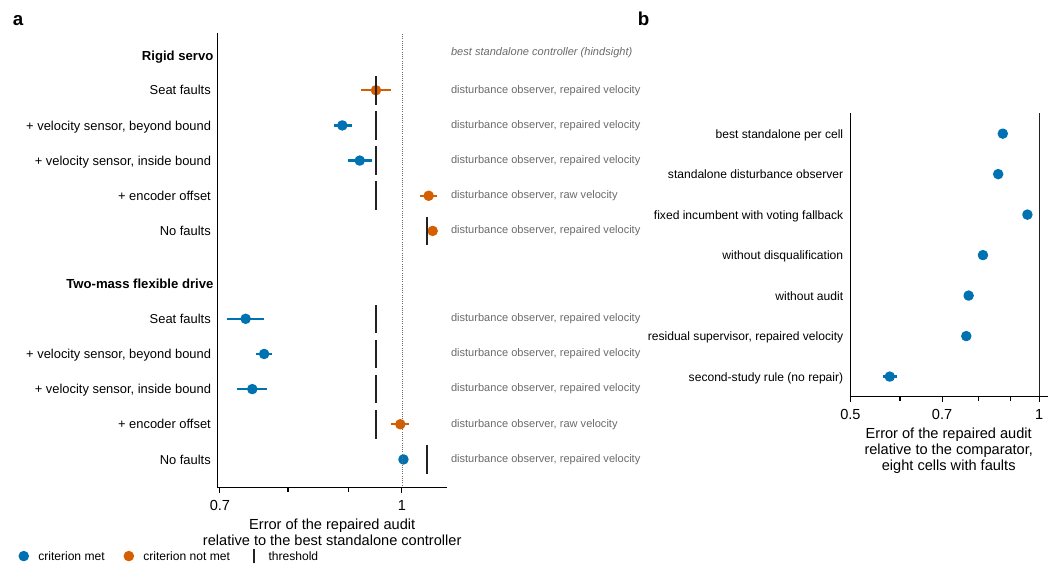}}
\caption{Outcome of the third study cell by cell. (a) Error of the repaired audit relative to the best standalone controller of each cell, which is named at the right, as a paired geometric-mean ratio with a 95\% bootstrap interval from \val{g1_n_cell} episodes. Vertical ticks mark the thresholds of the criterion fixed before the test, 0.95 in cells with faults and 1.05 in cells without. The criterion is met in six cells, five of the eight with faults and one of the two without, and not met in four: the rigid servo without faults and with an encoder offset, where the repaired audit has 5--6\% more error; the rigid servo with seat faults, where its 5\% reduction is not shown to exceed the margin; and the two-mass drive with an encoder offset, where the two rules are equal. (b) Error of the repaired audit relative to seven other rules, pooled over the eight cells with faults. Values below 1 favor the repaired audit.\label{fig:gate}}
\end{figure*}

The criterion is not met. It holds in five of the eight cells with faults and in one of the two cells without, that is, in \val{g1_n_pass} of the ten cells of \val{g1_n_cell} fresh episodes each (Table~\ref{tab:gate} and Fig.~\ref{fig:gate}(a)). The repaired audit has lower error than the best standalone controller in \val{g1_n_better} cells, namely under seat faults and under both velocity-sensor faults on both plants, by \val{g1_servo_gain}\% on the rigid servo and by \val{g1_flex_gain}\% on the two-mass drive. In one of these cells, seat faults on the rigid servo, the ratio is \val{g1_gate_servo_seat}, so that the reduction is not shown to exceed the margin. The repaired audit has higher error in \val{g1_n_worse} cells, by 5--6\% on the rigid servo without faults and with encoder offsets, and it is within 1\% of the comparator in the two corresponding cells on the two-mass drive.

\begin{table*}
\caption{Outcome of the third study in each of the ten cells. Errors are geometric means of the normalized squared tracking error ($\times10^{-6}$) over \val{g1_n_cell} episodes. Ratios are paired geometric-mean ratios with 95\% bootstrap confidence intervals, and values below 1 favor the repaired audit. The best standalone controller is chosen in hindsight for each cell and is the disturbance-observer design in every cell. The criterion requires the upper end of the interval to lie below the threshold. It is met in six cells: five of the eight with faults and one of the two without. The column ``first-study weights'' gives the ratio to the best standalone controller of the same rule with the voting weights of the first study, tuned on the rigid servo with learned seats, in place of the weights retuned for each plant; with those weights the criterion is met in \val{w0_n_pass} cells. The fixed incumbent with voting fallback has the same audit and falls back on the election while its seat is disqualified by the residual test, which occurs in \val{fb_fault_range}\% of the samples of the cells with faults.\label{tab:gate}}
\centerline{\resizebox{\textwidth}{!}{\begin{tabular}{llrrcccccc}\toprule
Plant & Faults & Repaired & Best & Ratio to best & Threshold & Criterion & Same, first-study & Ratio to residual & Ratio to fixed incumbent\\
 & & audit & standalone & standalone & & & weights & supervisor, repair & with voting fallback\\\midrule
Rigid servo & None & 0.88 & 0.82 & 1.06 (1.06--1.07) & 1.05 & Not met & 1.06 (1.06--1.07) & 0.70 (0.69--0.71) & 1.01 (1.01--1.02) \\
 & Seat & 0.93 & 0.98 & 0.95 (0.92--0.98) & 0.95 & Not met & 0.96 (0.93--0.98) & 0.65 (0.63--0.67) & 0.96 (0.94--0.98) \\
 & Seat, velocity offset beyond bound & 2.59 & 2.92 & 0.89 (0.88--0.90) & 0.95 & Met & 0.88 (0.87--0.90) & 0.82 (0.80--0.84) & 0.95 (0.94--0.97) \\
 & Seat, velocity bias inside bound & 1.06 & 1.16 & 0.92 (0.90--0.94) & 0.95 & Met & 0.93 (0.91--0.96) & 0.63 (0.61--0.65) & 0.97 (0.94--0.99) \\
 & Seat, encoder offset & 3.18 & 3.02 & 1.05 (1.04--1.07) & 0.95 & Not met & 1.06 (1.04--1.07) & 0.81 (0.79--0.83) & 0.99 (0.98--1.00) \\
\addlinespace[3pt]
Two-mass drive & None & 0.33 & 0.33 & 1.00 (1.00--1.01) & 1.05 & Met & 1.05 (1.04--1.06) & 0.67 (0.66--0.67) & 0.95 (0.95--0.96) \\
 & Seat & 0.38 & 0.51 & 0.74 (0.71--0.76) & 0.95 & Met & 0.77 (0.74--0.80) & 0.65 (0.64--0.66) & 0.95 (0.94--0.97) \\
 & Seat, velocity offset beyond bound & 1.85 & 2.43 & 0.76 (0.75--0.77) & 0.95 & Met & 0.75 (0.74--0.76) & 1.03 (1.01--1.05) & 0.89 (0.88--0.90) \\
 & Seat, velocity bias inside bound & 0.51 & 0.68 & 0.75 (0.73--0.77) & 0.95 & Met & 0.75 (0.73--0.78) & 0.73 (0.72--0.74) & 0.95 (0.95--0.96) \\
 & Seat, encoder offset & 2.30 & 2.31 & 1.00 (0.98--1.01) & 0.95 & Not met & 1.01 (0.99--1.02) & 0.88 (0.87--0.89) & 0.99 (0.99--1.00) \\
\addlinespace[3pt]
\bottomrule\end{tabular}}}
\end{table*}

\begin{figure*}
\centerline{\includegraphics[width=0.95\textwidth]{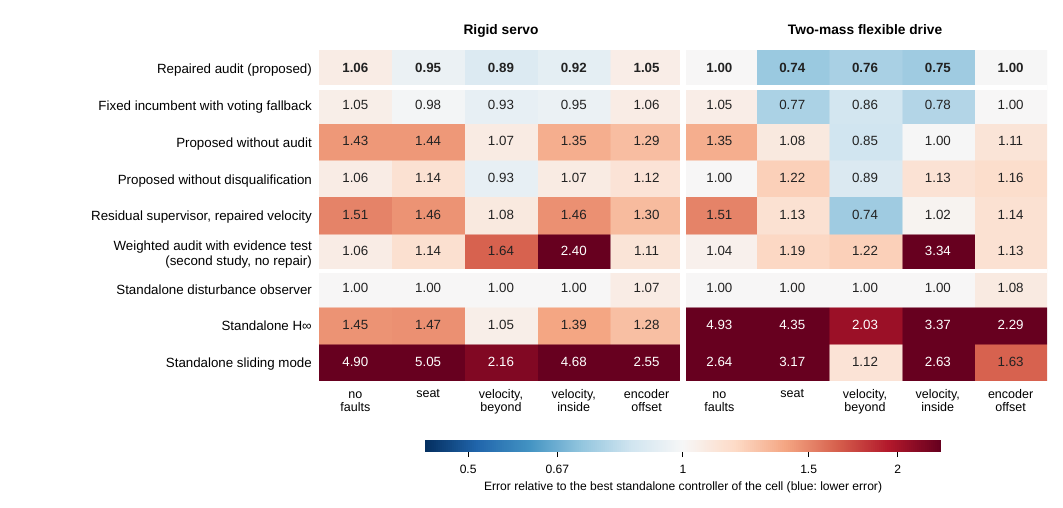}}
\caption{Who wins where in the third study. Error of nine rules relative to the best standalone controller of each cell, as geometric-mean ratios over \val{g1_n_cell} episodes. Blue marks lower error than that controller, and red marks higher error. The first row is the repaired audit. Rows two to four change one layer of it. Rows five and six are the residual supervisor and the rule of the second study. Rows seven to nine are standalone controllers with repaired velocity. The standalone disturbance-observer controller is the reference in eight cells, and the same controller with raw velocity is the reference in the two cells with encoder offsets.\label{fig:third}}
\end{figure*}

\subsection{The Strongest Comparisons}
Three comparisons carry the result.

\textit{Against the standalone controller selected in hindsight.} Pooled over the eight cells with faults, the error of the repaired audit is \val{g1_pool_vs_best} of that of the best standalone controller of each cell, a reduction of \val{g1_pct_pool_vs_best}\%. Over all ten cells the reduction is \val{g1_pct_pool_vs_best_all10}\%. In every cell the best standalone controller is the disturbance-observer design, with repaired velocity in eight cells and with raw velocity in the two cells with encoder offsets. Against that one design, selected in advance and supplied with the repaired velocity in every cell, the repaired audit has \val{g1_pct_pool_single_sar4}\% less error across the cells with faults (ratio \val{g1_pool_single_sar4}). Every other standalone variant is far behind (ratios \val{g1_single_range}).

\textit{Against a fixed incumbent with voting fallback under the same audit.} When the election is replaced by a fixed incumbent with voting fallback, with the disturbance-observer seat as the incumbent, and the challenger selection, the audit, the repair, and the disqualification are kept, the repaired audit has \val{g1_pct_pool_fixed}\% less error than the resulting rule (ratio \val{g1_pool_fixed}). The comparator is not entirely free of the election. Its incumbent holds office whenever its nomination is admitted and not disqualified; while the residual test disqualifies it, the election winner holds office for that sample. In the test episodes, an analysis added in revision, this fallback occurs in \val{fb_fault_range}\% of the samples of the eight cells with faults and in at most \val{fb_nofault_max}\% of the samples of the two cells without, in every case through disqualification and never because the nomination of the incumbent was not admitted, and in \val{fb_during_fault_share}\% of the fallback samples a fault is acting on the incumbent seat itself, which is under a fault in \val{fault4_share}\% of all samples. The \val{g1_pct_pool_fixed}\% therefore measures the benefit of holding the election at every sample over holding it only while the incumbent is disqualified. The election at every sample is distinguishable from this comparator in most cells, but its contribution is small: the ratio lies between \val{g1_r_fixed_flex_vout} and \val{g1_r_fixed_servo_none} across the ten cells, and it favors the comparator on the rigid servo without faults.

\textit{Against the rule with one layer removed.} The repaired audit has \val{g1_pct_pool_noaudit}\% less error than the same rule without the audit and \val{g1_pct_pool_noscreen}\% less than the same rule without disqualification. Its error is \val{g1_pool_residual_r} of that of the residual supervisor with the same repair and \val{g1_pool_R2} of that of the weighted audit with the evidence test, the rule of the second study. A velocity bias inside the declared bound, the clearest failure of the second study, is now among the cells in which the repaired audit leads. Table~\ref{tab:layers} collects these contrasts. The rule of the second study differs from the repaired audit in the repair, the disqualification, and the weights together.

\begin{table}
\caption{Contribution of each layer in the third study. Each row gives the error of the repaired audit relative to another rule, pooled over the eight cells with faults, as a paired geometric-mean ratio with a 95\% bootstrap confidence interval. Values below 1 favor the repaired audit. The first four rules differ from the repaired audit in one layer. The election contributes least, and the audit and the disqualification contribute about a fifth each.\label{tab:layers}}
\centerline{\resizebox{\columnwidth}{!}{\begin{tabular}{@{}lc@{}}\toprule
Rule compared with the repaired audit & Ratio\\\midrule
Fixed incumbent with voting fallback & \val{g1_pool_fixed}\\
Voting weights of the first study & \val{g1_pool_w0}\\
No disqualification & \val{g1_pool_noscreen}\\
No audit & \val{g1_pool_noaudit}\\
Residual supervisor with repair & \val{g1_pool_residual_r}\\
Rule of the second study (evidence test, no repair) & \val{g1_pool_R2}\\
Best standalone controller of each cell & \val{g1_pool_vs_best}\\
Standalone disturbance observer with repair & \val{g1_pool_single_sar4}\\\bottomrule
\end{tabular}}}
\end{table}

\subsection{When the Extra Layers Earn Their Complexity}
Table~\ref{tab:gate} and Figs.~\ref{fig:gate} and~\ref{fig:third} support a differentiated answer. The repaired audit runs five controllers, the velocity repair, two set-membership estimators, a residual test, an admission check, an election, and an audit whose verdict uses two evaluations of \eqref{eq:J} at every sample. The alternative that it must justify itself against is one disturbance-observer controller with the same velocity repair.

No claim is made that the complete design meets the 2~ms sample time on a control target. The only timing available is that of the NumPy implementation that produced the results, measured at batch size one over one episode of the rigid servo with seat faults on a shared virtual machine (Table~\ref{tab:timing}). In that implementation one cycle of the repaired audit, which includes the simulation of the plant and the recording of diagnostics, takes \val{t_R3_med}~ms at the median and \val{t_R3_p99}~ms at the 99th percentile. The tube model predictive seat alone accounts for about half a millisecond, and the two estimators for another half; the election and the audit together cost about an eighth of a millisecond, and the audit costs nearly the same whether it evaluates two commands or five, because the evaluation is vectorized. The fixed incumbent with voting fallback and the rule without the audit are not cheaper by more than a few tenths of a millisecond, because the seats and the estimators dominate. Whether the design fits a 2~ms cycle on a target therefore depends on the implementation of the five seats and of the estimators, not on the arbitration.

\begin{table}
\caption{Time of one control cycle and of its parts in the NumPy implementation of the third study, at batch size one, in microseconds (one-cycle rows in milliseconds), over one episode of 2000 samples of the rigid servo with seat faults (first 50 samples discarded; for each rule, the run with the lowest median of three runs) and 3000 repetitions for the parts. The cycle times include the simulation of the plant and the diagnostics. Values are from a shared virtual machine and are indicative; the 99th percentiles in particular vary between runs. The residual test is not timed separately. Timing was added in revision.\label{tab:timing}}
\centerline{\resizebox{\columnwidth}{!}{\begin{tabular}{@{}lrr@{}}\toprule
 & Median & 99th percentile\\\midrule
\multicolumn{3}{@{}l}{\textit{One cycle}}\\
Repaired audit (complete design) & \val{t_R3_med}\,ms & \val{t_R3_p99}\,ms\\
Fixed incumbent with voting fallback & \val{t_fixed_med}\,ms & \val{t_fixed_p99}\,ms\\
Repaired audit without the audit & \val{t_noaudit_med}\,ms & \val{t_noaudit_p99}\,ms\\
Residual supervisor with repair & \val{t_residual_med}\,ms & \val{t_residual_p99}\,ms\\
\addlinespace[2pt]
\multicolumn{3}{@{}l}{\textit{Parts of one cycle}}\\
Tube model predictive seat & \val{t_mpc_med} & \val{t_mpc_p99}\\
Each of the other four seats & \val{t_seat_med} & \val{t_seat_p99}\\
Velocity repair & \val{t_repair_med} & \val{t_repair_p99}\\
Set-membership estimator (each of two) & \val{t_est_med} & \val{t_est_p99}\\
Admission check of five nominations & \val{t_adm_med} & \val{t_adm_p99}\\
Backup law & \val{t_backup_med} & \val{t_backup_p99}\\
Election & \val{t_elect_med} & \val{t_elect_p99}\\
Audit of two commands & \val{t_audit2_med} & \val{t_audit2_p99}\\
Audit of five commands, as implemented & \val{t_audit5_med} & \val{t_audit5_p99}\\\bottomrule
\end{tabular}}}
\end{table}

The extra layers earn their complexity under three conditions that hold together in the benchmark. The faults bias the commands of seats or the velocity measurement. The plant differs from the model for which the controllers are tuned. And no single design is known in advance to be the right one. On the two-mass drive, for which only the voting weights were retuned, the repaired audit has about a quarter less error than the best standalone controller in the three cells with seat or velocity faults (Table~\ref{tab:gate}). The same three cells show a reduction of \val{w0_flex_gain}\% with the voting weights of the first study, which were tuned on the rigid servo with learned seats (Table~\ref{tab:gate}, column ``first-study weights''), so that the gain in these cells is carried by the parts that were not tuned for the drive: the controllers, the audit, the repair, and the residual test. The retuned weights matter elsewhere. In the cell of the drive without faults they bring the error from 1.05 to 1.00 times that of the standalone controller, and on the rigid servo with a velocity bias inside the bound from 0.93 to 0.92; with the first-study weights the criterion would be met in \val{w0_n_pass} cells instead of six. On the rigid servo, for which the controllers are tuned, the reduction in the same three cells is \val{g1_servo_gain}\%.

The extra layers do not earn their complexity in the other cells. Without faults there is nothing to arbitrate, and on the rigid servo the arbitration costs \val{g1_pct_servo_none}\%. With encoder offsets, the reference of the repair is itself faulty, every rule is misled, and the repaired audit is 5\% worse on the rigid servo and equal on the two-mass drive.

The first row of Fig.~\ref{fig:third} and the second row are nearly the same. Most of the benefit is therefore obtained by pooling several controllers under an audit with sound evidence, and little by the election. A designer who must economize can replace the election by a fixed disturbance-observer incumbent with voting fallback and forgo a reduction of \val{g1_pct_pool_fixed}\%, or can drop to the standalone disturbance-observer controller with repaired velocity and forgo a reduction of \val{g1_pct_pool_single_sar4}\% across the cells with faults, provided that this design is known to be the right one. The rows of Fig.~\ref{fig:third} for the other two standalone designs show the price of a wrong choice, which is a factor between 1.05 and 5 depending on the cell.

\section{Which Form of Government Governs Best?}
The three studies allow the question of Fig.~\ref{fig:regimes} to be answered for the benchmark. The answer depends on what the loop has to survive.

\textit{With sound evidence, the court matters more than the electoral system.} In the first study, each of the three forms with a court in Fig.~\ref{fig:regimes} has lower error than each of the six forms without one, and the differences among the three forms with a court (\val{p_republic_appeal} to \val{p_switch_matched} of the error of the direct democracy) are small in comparison with the distance to plurality rule or to the technocracy. Two rules outside that figure qualify the statement: a learned selector without a court matches the rotating office, and a court that hears only the runner-up is worse than the meritocracy (Fig.~\ref{fig:first}(a)).

\textit{With corrupted evidence, a court without rules of evidence is the worst institution.} In the primary cell of the second study, the constitutional meritocracy has \val{c2_R1_flex_vout_standalone} times the error of an autocrat. The constitutional forms of the first study are not robust against a fault in what the court is told.

\begin{figure*}
\centerline{\includegraphics[width=0.95\textwidth]{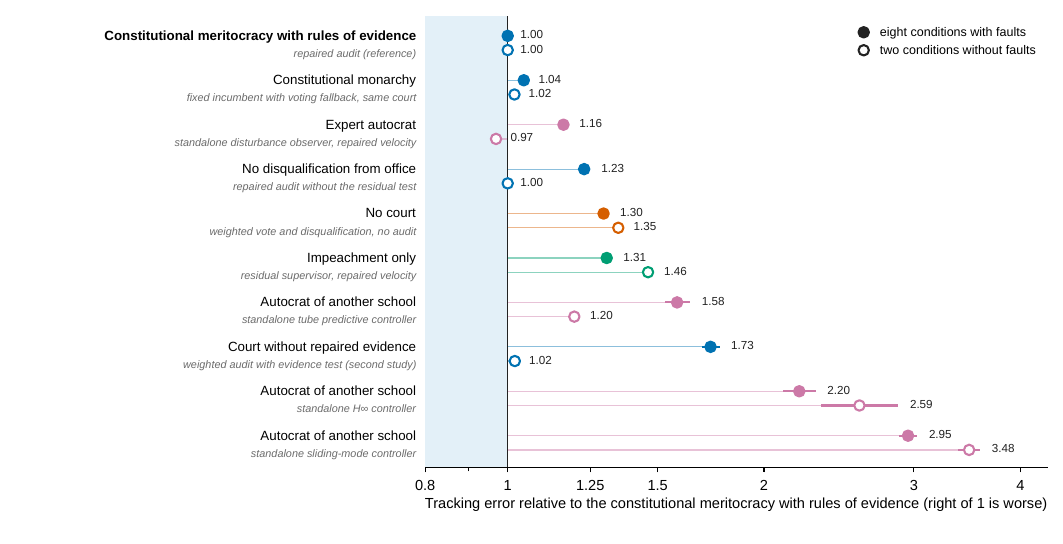}}
\caption{Forms of government in the third study. Tracking error of ten rules relative to the constitutional meritocracy with rules of evidence, which is the repaired audit, as paired geometric-mean ratios with 95\% bootstrap intervals, pooled over the eight conditions with faults (filled symbols) and over the two conditions without faults (open symbols). Values to the right of 1 indicate higher error than the reference. The engineering name of each rule is given in italics. The constitutional monarchy is within a few percent of the reference. The expert autocrat, a standalone disturbance-observer controller, is slightly better without faults and worse with them. Autocrats of other designs are far behind in both situations.\label{fig:verdict}}
\end{figure*}

\textit{With faults and repaired evidence, the full constitution has the lowest error, and a constitutional monarchy is nearly as good.} Fig.~\ref{fig:verdict} ranks the forms of government of the third study against the constitutional meritocracy with rules of evidence; it restates the contrasts of Table~\ref{tab:layers} in political names and adds the conditions without faults. Across the eight conditions with faults, the constitutional monarchy, a fixed incumbent with voting fallback, is within \val{g1_pct_pool_fixed}\% of the full constitution, the expert autocrat has \val{v_sar4_fault} times its error, and every form that lacks the court, the disqualification, or the repaired evidence has \val{v_R3_noscreen_fault} to \val{v_R2_fault} times its error.

\textit{Without faults, the expert autocrat is at least as good.} In the two conditions without faults, the expert autocrat has \val{v_sar4_peace} of the error of the full constitution, which reflects an excess of \val{g1_pct_servo_none}\% for the full constitution on the rigid servo and no difference on the two-mass drive.

\textit{The risk of autocracy is the choice of the autocrat.} The expert autocrat is the best single ruler in every condition, but it is identified in hindsight. Autocrats of the other designs shown in Fig.~\ref{fig:verdict} have \val{v_sar2_peace} to \val{v_sar1_peace} times the error of the full constitution without faults and \val{v_sar2_fault} to \val{v_sar1_fault} times its error with faults.

On this benchmark, the best form of government is therefore a layered one: a bill of rights that binds every ruler under the declared model, a court that hears one appeal per sample, rules of evidence that repair what the court is told, and disqualification of faulty seats. Whether the incumbent is elected or appointed matters little. A single expert ruler is simpler and is slightly better when nothing fails, and the constitution protects against failures and against the appointment of the wrong ruler.

\section{When Can a Verdict Be Reversed?}
The failure of the audit under sensor faults raises the question of whether the size of a dispute indicates how far a verdict can be trusted. It is tempting to argue that, because \eqref{eq:J} is convex in the command, the audit favors the candidate closer to its preferred command, so that an evidence error is harmless as long as it moves the preferred command by less than half the distance between the two candidates. The argument is wrong, and this section replaces it by an exact condition and an empirical relationship.

\subsection{An Exact Condition for a Quadratic Cost}
Suppose that, over the interval between the two candidates, the audited cost is quadratic, $J(a)=J^\star+c\,(a-a^\star)^2$ with $c>0$ and minimizer $a^\star$. Let the incumbent $a_i$ and the challenger $a_c$ be separated by the dispute $d=|a_c-a_i|$, and let $z=(a^\star-a_i)/(a_c-a_i)$ be the position of the minimizer between them, so that $z=0$ at the incumbent and $z=1$ at the challenger. Then
\begin{equation}
J(a_i)-J(a_c)-\eta=cd^2\,(2z-1)-\eta, \label{eq:margin}
\end{equation}
and by \eqref{eq:appeal} the challenger is applied if and only if
\begin{equation}
z\ge z_0=\frac12+\frac{\eta}{2cd^2}. \label{eq:z0}
\end{equation}
The verdict depends on the side of the threshold $z_0$ on which the minimizer lies, and on nothing else. Without a margin the threshold is the midpoint, and the margin moves it toward the challenger (Fig.~\ref{fig:trust}(a)).

Suppose now that an error $\delta$ (rad/s) in the velocity evidence moves the minimizer by $\kappa\delta$ (N$\,$m), where $\kappa=\val{g1_kappa}$~N$\,$m per rad/s for the benchmark, and thus its position by $\Delta z=\kappa\delta/(a_c-a_i)$. A minimizer at the threshold itself belongs to the challenger, because a tie in \eqref{eq:appeal} goes to the challenger and \eqref{eq:z0} is therefore not strict. The verdict is reversed if and only if the minimizer moves to the other side of the threshold, toward the incumbent ($\Delta z<0$) when $z\ge z_0$ and toward the challenger ($\Delta z>0$) when $z<z_0$, and far enough:
\begin{equation}
\kappa\,|\delta|\;\begin{cases}>d\,(z-z_0) & \text{if } z\ge z_0,\\ \ge d\,(z_0-z) & \text{if } z<z_0.\end{cases} \label{eq:cross}
\end{equation}
In both cases the right-hand side is $d\,|z-z_0|$, the distance of the true minimizer from the threshold. It is not bounded below by any multiple of the dispute. For a symmetric quadratic cost without margin and candidates at 0 and 1, a minimizer at 0.49 favors the incumbent and a minimizer at 0.51 favors the challenger, so that an evidence error with $\kappa|\delta|=0.02\,d$ reverses the verdict. No threshold on the ratio
\begin{equation}
x=\frac{\kappa\,|\delta|}{d} \label{eq:x}
\end{equation}
can therefore guarantee a verdict. A guarantee requires the decision margin itself: by \eqref{eq:margin}, the verdict is preserved if $|J(a_i)-J(a_c)-\eta|>2cd\,\kappa|\delta|$. The cost \eqref{eq:J} is a maximum of quadratics and is quadratic only where one vertex of the audit model is active for both candidates, so that even this condition is exact only locally.

\subsection{An Empirical Relationship}
\begin{figure*}
\centerline{\includegraphics[width=\textwidth]{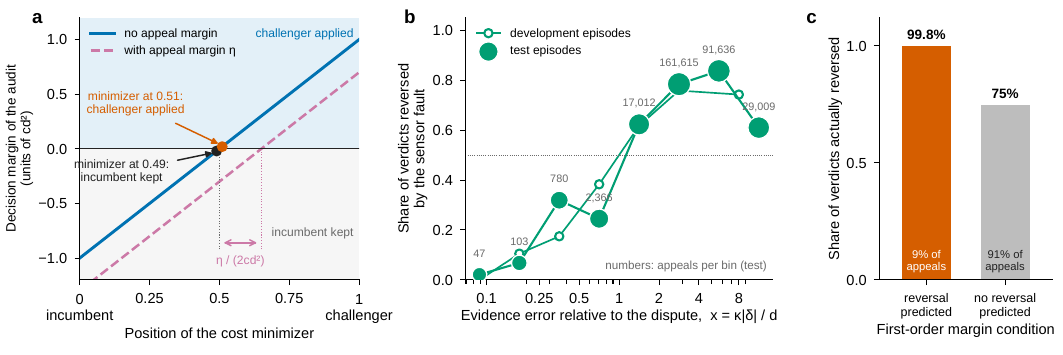}}
\caption{Reversal of verdicts of the audit by a sensor fault. (a) Exact condition for a quadratic cost. The decision margin of the audit, in units of $cd^2$, where $c$ is the curvature of the cost and $d$ is the dispute between the two commands, is linear in the position of the cost minimizer between incumbent and challenger. The challenger is applied when the margin is zero or positive, as in \eqref{eq:appeal}. Without an appeal margin $\eta$, minimizers at 0.49 and 0.51 lead to opposite verdicts, so that an evidence error that moves the minimizer by 2\% of the dispute can reverse a verdict. The appeal margin moves the threshold toward the challenger by $\eta/(2cd^2)$ and does not remove the effect. (b) Empirical relationship in the third study. The share of verdicts that are reversed relative to the same audit with fault-free measurements is shown against the ratio $x$ of the evidence error in command units to the dispute, for heard appeals during velocity-sensor faults without repair, in development episodes (open symbols) and in test episodes (filled symbols, with the number of appeals in each bin). Reversals are rare for small $x$ and frequent for large $x$, but no value of $x$ excludes them. (c) Test of a first-order margin condition on the test episodes. Where the condition predicts a reversal, almost every verdict is reversed. Where it predicts none, three quarters of the verdicts are reversed nevertheless, so that the condition is not a usable predictor.\label{fig:trust}}
\end{figure*}

The ratio $x$ remains a useful empirical indicator. Fig.~\ref{fig:trust}(b) shows, for \val{g1_n_appeals} heard appeals during velocity-sensor faults without repair in the test episodes, the share of verdicts that differ from the verdict of the same audit supplied with fault-free measurements. The share is \val{m_flip_x0}\% for $x<0.125$ and \val{m_flip_x1}\% for $0.125\le x<0.25$, is \val{m_flip_x3}--\val{m_flip_x2}\% for $0.25\le x<1$, rises to \val{m_flip_x4}--\val{m_flip_x6}\% for $1\le x<8$, and is \val{m_flip_x7}\% for $x\ge8$. The relationship is not monotone, and reversals occur at every value of $x$, as \eqref{eq:cross} predicts. The plan of the third study fixed two thresholds for this relationship before the test, agreement of at least 0.90 for $x<0.25$ and at most 0.70 for $x>1$. Both are met (\val{g1_agree_lo} and \val{g1_agree_hi}). They were motivated by the midpoint argument rejected above, and the result is therefore reported as an empirical regularity and not as the confirmation of a derived boundary.

The benchmark operates almost entirely at large $x$. The seat faults create disputes of 0.2--0.6~N$\,$m, a velocity offset beyond the declared bound corresponds to 0.6--1.7~N$\,$m in command units, and a bias inside the bound to 0.2--0.4~N$\,$m. Only \val{m_share_xlt1}\% of the recorded appeals have $x<1$. The evidence error is as large as the dispute or larger, and \val{m_flip_all}\% of all verdicts during faults are reversed.

A first-order version of the margin condition was tested after the third study on the same appeals, with the sensitivity of the decision margin to a shift of the velocity estimate computed for each appeal. The result is shown in Fig.~\ref{fig:trust}(c). Where the condition predicts a reversal, the verdict is reversed in \val{m_flip_pred}\% of appeals. Where it predicts none, the verdict is nevertheless reversed in \val{m_flip_notpred}\% of appeals, and the overall accuracy of the prediction is \val{m_accuracy}\%. A shift of the velocity estimate therefore does not capture the effect of a sensor fault on the audit. A plausible reason, which is not tested here, is that the fault also changes the position box and the load interval of the estimator, on which \eqref{eq:J} depends. The practical conclusion is the one drawn in the third study. The size of a dispute does not certify a verdict, a rule that hears an appeal only when the dispute exceeds a guaranteed bound on the evidence error raises the error and was dropped during development, and the effective remedy is to repair the evidence before it reaches the audit.

\section{Guidelines for Designers}
The three studies support the following guidelines, within the limits stated in the next section.

\textit{Write the bill of rights first.} A shared admission check with a certified backup keeps every arbitration rule within the limits under the declared model and allows rules to be compared on performance alone. The check consists of four inequalities per command.

\textit{Do not trust a bare majority against shared faults or small biases.} Voting outvotes a single seat whose command lies far from the others. It fails when the majority shares a fault, and it can elect a biased command that lies near the center of the proposals.

\textit{Give distant proposals a hearing.} Most of the benefit of the audit comes from challengers far from the consensus. Reviewing only the runner-up forfeits it.

\textit{Give the court rules of evidence.} An audit that shares its sensors with the fault can be worse than no audit. A consistency relation between redundant measurements should be used to repair the evidence. The size of a dispute does not certify a verdict.

\textit{Disqualify faulty seats for the duration of the fault.} Disqualification by a residual test and a per-sample audit are complementary: the complete rule has \val{g1_pct_pool_noscreen}--\val{g1_pct_pool_noaudit}\% less error than the rule without one of them.

\textit{Measure every constitution against a true autocrat.} An interface built for redundancy can handicap a controller that runs alone, through back-calculation and through observers driven by the applied command. Both effects reverse conclusions in this work.

\textit{Ask whether an expert autocrat suffices.} In the benchmark, a disturbance-observer controller with repaired velocity is the best single design in every cell, and the complete rule has \val{g1_pct_pool_single_sar4}\% less error than that design across the cells with faults. The complete rule is the better choice when the right single design is not known in advance or the plant departs from the design model.

\textit{Do not expect much from the electoral system.} A fixed incumbent with voting fallback under the same audit, which holds the election only while the incumbent is disqualified, is within a few percent of the weighted vote in most cells.

\section{Limitations}
The political vocabulary is an analogy. The seats are algorithms with identical sensors, without interests, and without the strategic behavior that voting theory studies, and no conclusion about political systems follows from the results. All evidence is from simulation of single-axis plants, and no hardware experiment is reported. The criterion of the third study is not met. The seat faults are output biases, which a standalone controller with a disturbance observer rejects by design; faults that such a controller cannot reject, such as a frozen or erratic output, are not studied and would favor redundancy. The seats share all their sensors, so that a dissenting seat holds no private evidence. The residual supervisor is a simple detector, and a detector with change detection or fault estimation would be a stronger baseline. The velocity repair and the evidence test are designed after development runs have shown the failures they address, for fault classes chosen by the authors, and neither detects a consistent corruption of both sensors. The comparison with truly standalone controllers in the second study and the test of the margin condition are made after the respective tests. The two-mass drive is collocated and lightly loaded, and tracking is scored on the motor side; the voting weights of the third study are retuned for that drive, and all other parts are tuned on the rigid servo. Theorem~\ref{thm:safety} bounds position and velocity under the declared model, and safety outside that model is observed and not proved. Timing is reported for the NumPy implementation only, and no real-time implementation exists. The learned comparators of the first study are weak, and intervals are conditional on the tuned components.

\section{Conclusion}
Which form of government should rule a redundant feedback loop? On the benchmark of this paper, the answer is a constitutional one. A bill of rights, in the form of an admission check that precedes every other decision, keeps every ruler and every majority within the limits of the plant and is proved to do so. A court that hears one losing proposal per sample halves the tracking error of a direct democracy. The court needs rules of evidence, because a sensor fault shared by all parties turns it into the dominant source of error, and the size of a dispute does not reveal whether a verdict can be believed. With repaired evidence and with faulty seats disqualified, the constitutional meritocracy has 13\% less error than the best standalone controller of each condition, pooled over the conditions with faults, but it does not meet the prespecified criterion, which requires at least 5\% less error in each of the eight conditions with faults and at most 5\% more in each of the two without, each with 95\% confidence; the criterion holds in five of the eight conditions with faults and in one of the two without (Table~\ref{tab:gate}). It gains 24--26\% on the flexible drive under controller-output and velocity-sensor faults and 5--11\% on the rigid servo under the same faults, and it loses 5--6\% on the rigid servo without faults or with an encoder offset. The electoral system matters least: a constitutional monarchy, a fixed incumbent with voting fallback under the same court, retains almost all of the benefit. An expert autocrat, one disturbance-observer controller with the same repair, is the best single ruler in every condition and is the simpler choice when it is known to be the right one. A controller should overrule the majority when a court with sound evidence finds the dissenting command better, and it should never be able to overrule the bill of rights. The results concern feedback loops in simulation, and their extension to hardware, to multiple axes, and to seats with independent sensing remains open.

\appendices

\section{A Political Dictionary for Control Engineers}\label{app:dict}
The paper names the parts of an arbitration rule after political institutions. Table~\ref{tab:dict} gives the meaning of every term in the control loop, and Figs.~\ref{fig:poster} and~\ref{fig:regimes} give the origins of the names. The correspondence is one of structure. A seat has no interests and does not vote strategically, the electorate has five members with identical information, and the court is a calculation. What the analogy preserves is the division of powers: who proposes, who decides, who can overturn a decision, on what evidence, and within which limits.

\textit{Origins of the names.} Autocracy, democracy, and aristocracy are Greek: \textit{autokr\'ateia} is rule by oneself, \textit{d\=emokrat\'{\i}a} popular government, and \textit{aristokrat\'{\i}a} rule of the best \cite{etymonline}. In 1762, Catherine~II of Russia was styled ``Empress and Autocrat of all the Russias'' \cite{mw_autocrat}. In Athens, from about 594~BCE, the assembly of male citizens had final control over policy \cite{brit_ecclesia}, and most officials were chosen by lot, which kept a regular turnover in office \cite{brit_sortition}; rotation comes from the Latin \textit{rota}, a wheel \cite{mw_rotate}. Plurality, from the Late Latin \textit{pl\=ur\=alit\=as} \cite{etymonline}, names the rule under which the most votes win whether or not they form a majority, as in the election of the House of Commons of the United Kingdom \cite{ucl_fptp}. Compromise first meant a joint promise to abide by an arbiter's decision \cite{etymonline}, as in the Connecticut Compromise of 1787 \cite{brit_ct}. Meritocracy, from the Latin \textit{meritum}, was popularized by the satire of Michael Young in 1958 \cite{etymonline}, long after imperial China had begun to select its officials by competitive examination, a system abolished in 1905 \cite{brit_exam}. Technocracy, from the Greek \textit{t\'ekhn\=e}, was coined in 1919 by the Berkeley engineer W.~H. Smyth \cite{etymonline}. Polybius credited the stability of the Roman Republic to a constitution that mixed kingship, aristocracy, and democracy \cite{brit_mixed}. Constitution comes from the Latin \textit{c\=onstit\=uti\=o}, an act of settling \cite{etymonline}; in 1803, in \textit{Marbury v. Madison}, the Supreme Court of the United States first declared an act of Congress unconstitutional \cite{brit_marbury}. Bills of rights, adopted in England in 1689 and in the United States in 1791 \cite{brit_bor}, were meant, in the words of that court, to place certain subjects ``beyond the reach of majorities and officials'' \cite{barnette}.

\begin{table}[!t]
\caption{Political terms and their meaning in the control loop.\label{tab:dict}}
\centering
\footnotesize
\begin{tabular}{@{}>{\raggedright\arraybackslash}p{2.9cm}>{\raggedright\arraybackslash}p{5.5cm}@{}}
\toprule
Political term & Meaning in the control loop\\
\midrule
Seat & One controller that proposes a command\\
Parliament & The five redundant controllers\\
Constitution & The complete arbitration rule\\
Bill of rights & Admission check and backup law (safety filter)\\
Autocracy & One controller commands; fixed priority\\
Direct democracy & Equal rank-score vote; median\\
Plurality rule & Only first choices are counted\\
Compromise & Mean of the proposals\\
Meritocracy & Vote with fixed weights learned from data\\
Rotating office & Supervisory switching\\
Technocracy & Worst-case optimal command of the audit model\\
Incumbent & Winner of the election\\
Challenger, appeal & One losing proposal that is audited\\
Court & Model-based audit of two commands\\
Burden of proof & Margin $\eta$ of the appeal\\
Rules of evidence & Evidence test; velocity repair\\
Disqualification from office & Exclusion of seats by a residual test\\
Constitutional democracy & Equal vote with appeal\\
Constitutional meritocracy & Weighted vote with appeal (weighted audit)\\
Constitutional monarchy & Fixed incumbent with appeal; the election fills the office while the incumbent is disqualified\\
Expert autocrat & Best standalone controller\\
\bottomrule
\end{tabular}
\end{table}

\section{How Groups Decide}\label{app:groups}
\begin{figure*}[!t]
\centerline{\includegraphics[width=0.9\textwidth]{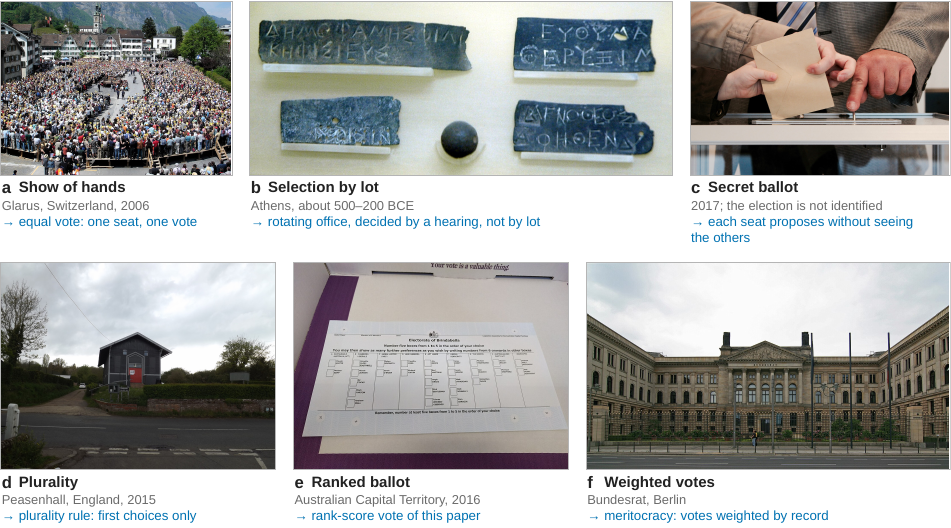}}
\caption{How groups decide. After each arrow is the counterpart of the method in the loop. (a) Show of hands at the Landsgemeinde of Glarus, 7~May 2006. (b) Bronze allotment plates for drawing Athenian jurors by lot, about 500--200~BCE, Agora Museum, Athens. (c) A ballot is cast, 2017; the election is not identified. (d) A polling station at Peasenhall, Suffolk, England, 7~May 2015. (e) Ballot paper for the electorate of Brindabella, Australian Capital Territory, 2016. (f) The Bundesrat, Berlin. The photographs illustrate the political practices only; they are not part of the study, and no person shown endorses a controller. Photos: (a) Adrian Sulc, Wikimedia Commons, CC BY-SA~3.0; (b) Jona Lendering, Livius.org, CC0~1.0; (c) Arnaud Jaegers, CC0~1.0; (d) \copyright{}~Geographer, Geograph Britain and Ireland, CC BY-SA~2.0; (e) Nick-D, Wikimedia Commons, CC BY-SA~3.0; (f) Jensens, Wikimedia Commons, public domain. All are shown in full and only scaled; sources and license links are listed in Appendix~\ref{app:credits}.\label{fig:groups}}
\end{figure*}

Groups that must act as one have found several ways to turn many opinions into one decision, and the arbitration rules of this paper borrow from them (Fig.~\ref{fig:groups}). Some of the oldest are still in use. In the Landsgemeinde, the open-air assembly that the cantons of Glarus and Appenzell Inner Rhodes still hold, citizens vote by a show of hands, and the majority is estimated rather than counted \cite{swissinfo_lg}. Athens filled most of its offices by lot \cite{brit_sortition} and drew its jurors at random with allotment machines, using a bronze or wooden ticket for each candidate \cite{chs_allot}. Lot rotates authority without asking who is best. The rotating office of this paper also rotates authority, but to the controller that wins a hearing.

Modern elections separate the casting of votes from their counting. With a secret ballot, introduced in Victoria and South Australia in 1856 \cite{brit_ballot}, each voter marks a paper alone. The seats of the loop also propose their commands without seeing those of the others. Under plurality rule, each voter names one candidate, and the candidate with the most votes wins, majority or not, as in elections to the UK House of Commons \cite{ucl_fptp}. Ranked ballots ask for an order instead. The ballot paper of the Australian Capital Territory asks voters to number at least five candidates in the order of their choice \cite{act_ballot}, and ranked-choice voting in Maine, first used in 2018, eliminates the last-placed candidates round by round \cite{maine_rcv}. The election of this paper also uses ranked ballots but counts them by points (Appendix~\ref{app:voting}). Finally, votes can be weighted. In the German Bundesrat, each state has three to six votes according to its population \cite{bundesrat_votes}; in the meritocracy of this paper, the weight of each seat is fitted to its record on development data.

None of these methods checks a decision against its consequences. In the constitutional forms of this paper, that is the task of the court.

\section{Proof of Theorem~\ref{thm:safety}}\label{app:proof}
The proof uses the notation of Section~\ref{sec:bill}. A step of \eqref{eq:v} and \eqref{eq:q} with acceleration $a=\theta(u-\ell)$ maps $(q,v)$ to $(q+Tv+\frac12T^2a,\ v+Ta)$, and $|a|\le a_s$ for every admissible command, inertia, and load.

\textit{Three facts about one step.} (F1) If $a\le-a_b$, then $h^+$ does not increase. If $v+Ta\le0$, the new value is $q+Tv+\frac12T^2a\le q+T\max(v,0)\le h^+(q,v)$. Otherwise the new value $q+Tv+\frac12T^2a+\psi(v+Ta)$ is increasing in $a$ and equals $h^+(q,v)-T^2a_b$ at $a=-a_b$. (F2) For $|a|\le a_s$ and $|v|\le V$, $h^+$ increases by at most $\delta_h$. For $v\ge0$ and $v+Ta>0$ the increase is
\begin{equation}
Tv\Bigl(1+\frac{a}{a_b}\Bigr)+\frac32T^2a+\frac{T^2a^2}{2a_b}\le\delta_h,
\end{equation}
and the remaining cases are smaller. (F3) $|v|$ changes by at most $\delta_v$. The mirrored statements hold for $h^-$.

\textit{Step 1: an admitted command leads to a certified box.} Let $B_k$ contain the true state. For every state in $B_k$ and every admissible inertia and load, the acceleration lies in $[\underline a(u),\overline a(u)]$, so that the successor lies in $\mathrm{Pred}(B_k,u)$ and, by the measurement bounds, in $M_{k+1}$. Hence $B_{k+1}=\mathrm{Pred}(B_k,u)\cap M_{k+1}$ contains the true state and has widths of at most $2\bar n_q$ and $2\bar n_v$. Its upper corner is componentwise below the upper corner of $\mathrm{Pred}(B_k,u)$ and its lower corner above the lower corner. Since $h^+$ and $h^-$ are nondecreasing in both arguments, the four inequalities \eqref{eq:cert} for $\mathrm{Pred}(B_k,u)$, which define admission, imply them for $B_{k+1}$.

\textit{Step 2: the backup law is admitted at every certified box.} Let $B$ be certified, and let primes denote the corners of $\mathrm{Pred}(B,\beta(B))$. \textit{Case 1,} $\vhi>V-\delta_v$ and $u=-\ub$. The upper corner moves with $a=-a_b$ and the lower corner with $a=-a_s$. By (F1), $h^+(\qhi',\vhi')\le h^+(\qhi,\vhi)\le Q$, and $\vhi'<\vhi\le V$. Since $\vlo\ge\vhi-2\bar n_v$, condition \eqref{eq:P2} gives $\vlo'=\vlo-\delta_v>V-2\delta_v-2\bar n_v\ge0$. Hence $\vlo'\ge-V$ and $h^-(\qlo',\vlo')=\qlo'=\qlo+T\vlo-\frac12T\delta_v\ge\qlo\ge h^-(\qlo,\vlo)\ge-Q$. \textit{Case 2} is the mirror image. \textit{Case 3,} neither velocity condition is active, $h^+(\qhi,\vhi)>Q-\delta_h$, and $u=-\ub$. (F1) gives the upper inequality, $\vhi'\le\vhi\le V$, and $\vlo'\ge\vlo-\delta_v\ge-V$. For a box of velocity width at most $2\bar n_v$ inside the velocity limits, $h^+(\qhi,\vhi)-h^-(\qlo,\vlo)\le2\bar n_q+\psi(V)$. Hence $h^-(\qlo,\vlo)>Q-\delta_h-2\bar n_q-\psi(V)\ge-Q+\delta_h$ by \eqref{eq:P3}, and the mirrored (F2) gives $h^-(\qlo',\vlo')\ge-Q$. \textit{Case 4} is the mirror image. \textit{Case 5,} no condition is active. Both functions have slack $\delta_h$ and both velocity limits have slack $\delta_v$, so that (F2) and (F3) admit every command in $[-\ub,\ub]$. Condition \eqref{eq:P1} ensures $a_b>0$, on which (F1) and $\psi$ rely.

\textit{Step 3: induction over samples.} $B_0$ is certified. If $B_k$ is certified, the applied command is admitted at $B_k$, directly or by Step 2, and $B_{k+1}$ is certified and contains the true state by Step 1. Every state in a certified box satisfies $|q|\le Q$ and $|v|\le V$, and admitted commands and the backup command satisfy $|u|\le\ub$.

\textit{Step 4: between samples.} For $0\le t\le T$ within sample $k$, the acceleration $a$ is constant, $v(t)=v_k+at$, and $q(t)=q_k+v_kt+\frac12at^2$. The velocity is linear and lies between $v_k$ and $v_{k+1}$, so that $|v(t)|\le V$. If the velocity does not change sign, the position is monotone and lies between $q_k$ and $q_{k+1}$. If it changes sign, at $t^\star=-v_k/a\le T$, the position has one interior extremum, $q(t^\star)=q_k+\frac12v_kt^\star$, which differs from $q_k$ by at most $\frac12T|v_k|$, and its other extreme values are attained at the sample instants. For $v_k>0$, $q(t^\star)\le q_k+Tv_k\le h^+(q_k,v_k)\le h^+(\qhi_k,\vhi_k)\le Q$, and for $v_k<0$ the mirrored bound gives $q(t^\star)\ge-Q$. Hence $|q(t)|\le Q$ between samples.

\textit{Numerical checks.} Three tests accompany the proof in the reproducibility package \cite{repo}. The backup command is admitted at each of 800,000 sampled boxes, half of them at the boundary of the certified set. For 200,000 random boxes, commands, inertias, and loads, admitted commands keep every corner successor inside the certified set. For 300,000 random states in certified boxes, the limits hold on a grid of times within the sample and at the velocity reversal.

\section{Three Plants and Their Parameters}\label{app:plants}
Three plants are simulated. All share the sample time, the actuator, the sensors, and the declared model of Table~\ref{tab:par}, which is the only plant description available to the controllers, the estimator, and the audit.

\textit{Rigid servo.} The plant of \eqref{eq:v} and \eqref{eq:q} with lumped load $\ell_k=\tau_k+d_k+bv_k$, where $\tau_k$ is an external torque that changes in steps, $d_k$ is torque noise, and $b$ is viscous friction. The inertia $J=1/\theta$ is drawn for each episode from 0.85--1.15 times its nominal value of $2\times10^{-3}$~kg$\,$m$^2$ in typical conditions and from 0.72--1.38 times that value in the full-range conditions. The command is quantized to 12 bits.

\textit{Gravity-loaded link.} The rigid servo with two terms added to the load,
\begin{equation}
\ell_k=\tau_k+d_k+bv_k+g_\ell\sin q_k+f_c\tanh(v_k/v_c),
\end{equation}
where the gravity amplitude $g_\ell$ is drawn from 0.15--0.35~N$\,$m, the Coulomb friction $f_c$ from 0.01--0.04~N$\,$m, and $v_c=0.05$~rad/s. The external torque is scaled by 0.45, so that the lumped load stays inside its declared bound. The load depends on position, which no controller models. The link is used only in Fig.~\ref{fig:phase}(d)--(f), with every learned and tuned component frozen.

\textit{Two-mass flexible drive.} A motor of inertia $J_m$ drives a load of inertia $J_l$ through a shaft of stiffness $k$ and damping $c$,
\begin{equation}
\begin{aligned}
J_m\dot v&=u-d-bv-k(q-q_l)-c(v-v_l),\\
J_l\dot v_l&=k(q-q_l)+c(v-v_l)-b_lv_l-\tau,
\end{aligned}
\end{equation}
with $\dot q=v$ and $\dot q_l=v_l$. Inputs are constant over a sample, and the state is advanced with the exact zero-order-hold discretization. For each episode, $J_m$ is drawn from \val{c2_flex_Jm} and $J_l$ from \val{c2_flex_Jl} (both $\times10^{-3}$~kg$\,$m$^2$), the antiresonance frequency $\sqrt{k/J_l}/(2\pi)$ log-uniformly from \val{c2_flex_fa}~Hz, and the shaft damping ratio from \val{c2_flex_zeta}. Position and velocity are measured on the motor, and the motor angle is tracked. Seen from the motor, the shaft torque is part of the lumped load, and it is not constant over a sample. Whether the load respects its declared bounds depends on how strongly a rule excites the resonance, and the declared rate bound is exceeded in up to \val{c2_flex_rviol_R2}\% of samples under the weighted audit with the evidence test. The load side is not controlled: its root-mean-square error is \val{c2_load_min}--\val{c2_load_max}~mrad under every rule.

\begin{table}[!t]
\caption{Declared model and limits of the benchmark.\label{tab:par}}
\centering
\footnotesize
\begin{tabular}{@{}lll@{}}
\toprule
Quantity & Symbol & Value\\
\midrule
Sample time & $T$ & 2 ms\\
Episode length & & 4 s (2000 samples)\\
Inertia, declared range & $1/\theta$ & 1.4--2.8 $\times10^{-3}$ kg$\,$m$^2$\\
Load magnitude & $\lb$ & 0.8 N$\,$m\\
Load change per sample & & 0.075 N$\,$m\\
Position measurement error & $\bar n_q$ & 0.2 mrad\\
Velocity measurement error & $\bar n_v$ & 0.3 rad/s\\
Command limit & $\ub$ & 2 N$\,$m\\
Position limit & $Q$ & 3 rad\\
Velocity limit & $V$ & 20 rad/s\\
Guaranteed deceleration & $a_b$ & \val{ab} rad/s$^2$\\
Largest acceleration & $a_s$ & \val{as} rad/s$^2$\\
Audit horizon & $H$ & 25 samples\\
Audit velocity weight & $w$ & 1/60 s\\
\bottomrule
\end{tabular}
\end{table}

\section{Five Controllers for One Axis}\label{app:seats}
The seats are chosen to cover distinct design philosophies, so that their errors differ. Each is tuned with the same budget of random-search evaluations on development episodes of the rigid servo.

The \Hinf{} seat is the central controller of an output-feedback \Hinf{} problem solved with two Riccati equations \cite{doyle1989}, implemented in observer form with a slowly leaking integrator as performance weight. The sliding-mode seat uses an integral sliding surface with a boundary layer \cite{utkin1977}. The tube model predictive seat solves a quadratic program at every sample with a fixed number of operator-splitting iterations \cite{stellato2020}, tightens its constraints by a disturbance tube \cite{mayne2005}, and estimates a constant input disturbance for offset-free tracking \cite{pannocchia2003}; it can abstain from nominating. The adaptive seat is a passivity-based adaptive controller with an inertia and a load estimate \cite{slotine1987}. The disturbance-observer seat combines a proportional-derivative law with an observer of the lumped load \cite{ohnishi1996,sariyildiz2015}.

Two interface details matter more than the designs themselves. First, a seat that is not in command must not wind up. Every seat therefore receives the applied command, and back-calculation \cite{hanus1987} drives its integral states toward consistency with it. Second, observers inside the seats are driven by the applied command. Both choices are natural for a redundant arrangement, and both handicap a seat that rules alone under an output fault, because the seat is then informed of its own bias and does not reject it. A standalone comparator must be run without back-calculation and with its memory driven by its own command. With that correction, the disturbance-observer design is the best standalone controller in every cell of the third study.

\section{Voting on Continuous Commands}\label{app:voting}
Classical voting rules choose among a few discrete alternatives. A command is a real number, and five seats nominate five different numbers, so that a ballot must express how each seat regards the nominations of the others. Seat $i$ ranks all admitted nominations by their distance from its own nomination. With $m$ admitted nominations, the closest, which is its own, receives $m-1$ points, the next closest one point less, and so on, and ties share points. The scores are summed over seats, multiplied by a weight for each seat in the weighted variant, and the nomination with the largest total is elected. This is a rank-score rule of the Borda type applied to single-peaked preferences on a line \cite{black1948,fishburn1976}.

\textit{Property 1: with five seats and equal weights, the median outscores both extremes and is not outscored by its neighbors.} Let $x_{(1)}<\dots<x_{(5)}$ be the nominations and $S_{(j)}$ their scores. For $S_{(3)}-S_{(1)}$, the lowest seat contributes $2-4=-2$, the second seat at least $-1$, the median seat at least $+2$, and the two upper seats at least $+1$ each, so that $S_{(3)}-S_{(1)}\ge1$. For $S_{(3)}-S_{(2)}$, the lowest seat contributes $-1$, the second seat at least $-2$, and the three others at least $+1$ each, so that $S_{(3)}\ge S_{(2)}$. The remaining two inequalities follow by reflection. A tie with a neighbor is possible: for the commands $(0,1,3,10,11)$ the scores are $(9,12,12,10,7)$.

\textit{Property 2: with equal weights, a nomination that every other seat ranks uniquely last is not elected.} Uniquely last means farther from the nomination of that seat than every other admitted nomination, so that the seat gives it no points, not even a share of a tied last place. With $n\ge3$ voting seats of equal weight and $m\ge2$ admitted nominations, such a nomination receives at most $m-1$ points, all from its own seat. Each of the other $n-1$ seats gives all its $m(m-1)/2$ points to the other $m-1$ nominations, so that one of them receives at least $(n-1)m/2\ge m$ points. Both assumptions enter this count. With unequal weights, the count excludes the nomination only if the weight of its seat is less than $m/[2(m-1)]$ times the sum of the other weights. The weights of the first study do not meet this condition for their largest weight, and a nomination of that seat can then be elected although every other seat ranks it uniquely last.

\textit{What the properties do not cover.} Under equal weights, Property 2 applies to a faulty command that is farther from every healthy command than those are from each other. A smaller bias can leave the faulty command inside the spread of the others, and Property 1 then offers no protection, because the faulty command can be the median. Several seats that nominate almost the same wrong command rank each other first and win \cite{tideman1987}, which is the situation of case A in Fig.~\ref{fig:pair}. A seat with more than half of the total weight nearly dictates the outcome, and the weights tuned in the first study place \val{w_hinf_share}\% of the total on one seat. The weighted vote is then close to a fixed incumbent that the other seats can outvote only when they agree. Averaging has no robustness to a single faulty seat, because one extreme nomination moves the mean. Aggregates of many judgments can be accurate \cite{galton1907}, and diversity among the judges helps \cite{hong2004}, but only when their errors are not shared.

\section{Keeping Simulation Studies Honest}\label{app:honest}
A simulation study offers unlimited opportunities to adjust a method until it wins. The three studies reported here borrow safeguards from empirical science \cite{nosek2018}, and their limits are stated with them.

\textit{Protocol.} Each study separates development episodes from test episodes by random seed. Rules are tuned on development episodes only, with the same budget of 40 evaluations for every tuned rule; in the third study the voting weights of the repaired audit are retuned within that budget for each plant. Before any test episode is generated, an analysis plan fixes the endpoint, the comparisons, the margins, and the claims, and the plan, the code, and all tuned components are recorded with a cryptographic hash. The plans are not registered with a public registry, so the freeze is attested only by the authors. Test episodes are generated once. Rules are compared on identical episodes by the ratio of geometric-mean errors, with percentile bootstrap intervals from 10,000 resamples of episodes, and families of secondary comparisons are adjusted for multiplicity \cite{holm1979}. The intervals are conditional on the tuned components.

\textit{Outcomes of the prespecified claims.} The primary claim of the first study fails, that of the second study holds in its primary cell and is fragile, and the criterion of the third study fails in four of ten cells. Table~\ref{tab:dev} lists the analyses that are not in a plan. The code, the three plans with their hash manifests, the complete deviation log, the per-episode results, and the tests of the proof are collected in a reproducibility package \cite{repo}, which reproduces every number, table, and figure of this paper from the stored results.

\textit{What the safeguards do not prevent.} Development pilots reveal the likely outcome of a test before it is run, and the pilots are therefore disclosed. Baselines can be handicapped unintentionally, as the standalone controllers are by the common interface, and two corrections made after tests change conclusions. A derivation can be wrong while its prespecified test passes, as happened with the midpoint argument for the reversal of verdicts. In each case the plan makes the problem visible, which is its purpose.

\begin{table}[!t]
\caption{Analyses added after a test, and their effect on the conclusions.\label{tab:dev}}
\centering
\footnotesize
\begin{tabular}{@{}>{\raggedright\arraybackslash}p{0.95cm}>{\raggedright\arraybackslash}p{4.3cm}>{\raggedright\arraybackslash}p{2.75cm}@{}}
\toprule
Study & Analysis added after the test & Effect\\
\midrule
First & Best single seat without back-calculation & Equal vote with appeal no longer better\\
First & Adversarial seats to exercise admission and backup & None\\
First & Cell-by-cell comparison of link and servo & Descriptive only\\
Second & Controllers run as truly standalone designs & Weighted audit behind in 8 of 10 cells\\
Second & Other weight replicates, learned seats, pooled contrasts & Primary result shown to be fragile\\
Third & Decision-margin test of verdict reversal & Midpoint argument withdrawn\\
Third & Count of the election fallback of the fixed incumbent, timing of the complete design, identification error of the repair on the two-mass drive, count of suspended disqualifications and of resets of the information set (added in revision) & None; qualifications of two claims\\
\bottomrule
\end{tabular}
\end{table}

\section{Photo Credits}\label{app:credits}
{\small\raggedright\urlstyle{same}
The photographs illustrate the political analogy and are not part of the study. Each is reproduced in full, without cropping, retouching, or lettering; the only changes are scaling to the printed size and, for two of them, conversion from the Adobe~RGB to the sRGB color space. License texts: CC0~1.0, \url{https://creativecommons.org/publicdomain/zero/1.0/}; CC BY-SA~2.0, 2.5, 3.0, and 4.0, \url{https://creativecommons.org/licenses/by-sa/2.0/}, \url{https://creativecommons.org/licenses/by-sa/2.5/}, \url{https://creativecommons.org/licenses/by-sa/3.0/}, and \url{https://creativecommons.org/licenses/by-sa/4.0/}.
\begin{itemize}
\item Fig.~\ref{fig:poster}, Athens, and Fig.~\ref{fig:regimes}, direct democracy: the speakers' platform (bema) on the Pnyx, Athens. Jona Lendering, Livius.org, CC0~1.0, \url{https://www.livius.org/pictures/greece/athens/athens-pnyx/athens-pnyx-bema/}.
\item Fig.~\ref{fig:poster}, bills of rights: the engrossed Bill of Rights of the United States, 25~September 1789. National Archives, NAID 1408042, public domain, \url{https://www.archives.gov/founding-docs/downloads}.
\item Fig.~\ref{fig:poster}, \textit{Marbury v. Madison}, and Fig.~\ref{fig:regimes}, constitutional democracy: the US Supreme Court building, Washington, D.C., about 1943. Library of Congress, Prints and Photographs Division, FSA/OWI Color Photographs, LC-DIG-fsac-1a35454, no known restrictions on publication, \url{https://www.loc.gov/pictures/item/2017878871/}.
\item Fig.~\ref{fig:regimes}, autocracy: aerial view of the Winter Palace, St Petersburg, the former residence of the Russian tsars, 2016. Andrew Shiva/Wikipedia, CC BY-SA~4.0, \url{https://commons.wikimedia.org/wiki/File:RUS-2016-Aerial-SPB-Winter_Palace.jpg}.
\item Fig.~\ref{fig:regimes}, plurality rule: the Palace of Westminster, London, from the dome of Methodist Central Hall. \copyright{}~User:Colin/Wikimedia Commons/CC BY-SA~4.0, \url{https://commons.wikimedia.org/wiki/File:Palace_of_Westminster_from_the_dome_on_Methodist_Central_Hall.jpg}.
\item Fig.~\ref{fig:regimes}, compromise: Independence Hall, Philadelphia, where the Constitutional Convention met in 1787. Rdsmith4, Wikimedia Commons, CC BY-SA~2.5, \url{https://commons.wikimedia.org/wiki/File:Independence_Hall.jpg}.
\item Fig.~\ref{fig:regimes}, meritocracy: Chinese examination cells, Nanjing, April 2001. Dr.~Meierhofer, Wikimedia Commons, CC BY-SA~3.0, \urlNanking{}.
\item Fig.~\ref{fig:regimes}, technocracy: consoles in the restored Apollo Mission Operations Control Room, Johnson Space Center, Houston, 26~June 2019, shown as an example of control by experts. NASA/Robert Markowitz, jsc2019e035238, \url{https://www.nasa.gov/image-detail/jsc2019e035238/}; NASA images are generally not subject to copyright in the United States, \url{https://www.nasa.gov/nasa-brand-center/images-and-media/}.
\item Fig.~\ref{fig:regimes}, rotating office, and Fig.~\ref{fig:groups}(b): bronze allotment plates, Agora Museum, Athens. Jona Lendering, Livius.org, CC0~1.0, \url{https://www.livius.org/pictures/greece/athens/athens-agora/athens-agora-heliaia/athens-heliaia-allotment-plates}.
\item Fig.~\ref{fig:regimes}, constitutional meritocracy: the Curia Julia, the senate house of Rome, seen from the Palatine. Jona Lendering, Livius.org, CC0~1.0, \url{https://www.livius.org/pictures/italy/rome/rome-forum-romanum/rome-forum-curia-julia/curia-julia-seen-from-the-palatine/}.
\item Fig.~\ref{fig:polling}(a): Santeri Viinam\"aki, ``Election voting 20190414,'' Wikimedia Commons, CC BY-SA~4.0, \url{https://commons.wikimedia.org/wiki/File:Election_voting_20190414.jpg}.
\item Fig.~\ref{fig:groups}(a): vote at the Landsgemeinde, Glarus, 7~May 2006. Adrian Sulc, Wikimedia Commons, CC BY-SA~3.0, \url{https://commons.wikimedia.org/wiki/File:Landsgemeinde_Glarus_2006.jpg}.
\item Fig.~\ref{fig:groups}(c): hands at a ballot box, 7~May 2017; the election is not identified. Arnaud Jaegers, CC0~1.0, \url{https://commons.wikimedia.org/wiki/File:Arnaud_Jaegers_2017-05-07_(Unsplash).jpg}.
\item Fig.~\ref{fig:groups}(d): ``Peasenhall Polling Station,'' Suffolk, England, 7~May 2015. \copyright{}~Copyright Geographer, Geograph Britain and Ireland, licensed for reuse under CC BY-SA~2.0, \url{https://www.geograph.org.uk/photo/4465041}.
\item Fig.~\ref{fig:groups}(e): ballot paper of the 2016 election in the Australian Capital Territory, electorate of Brindabella. Nick-D, Wikimedia Commons, CC BY-SA~3.0, \url{https://commons.wikimedia.org/wiki/File:Ballot_paper_for_the_2016_ACT_election.jpg}.
\item Fig.~\ref{fig:groups}(f): the Bundesrat building, Leipziger Stra{\ss}e, Berlin. Jensens, Wikimedia Commons, released into the public domain by the photographer, \url{https://commons.wikimedia.org/wiki/File:Bundesrat_Berlin_facade.jpg}.
\end{itemize}}

% balance the columns of the last page (column break before this reference)
\IEEEtriggeratref{49}

\end{document}